%% file: main.tex
\documentclass[11pt]{article}

\PassOptionsToPackage{table,dvipsnames}{xcolor}
\usepackage[preprint]{acl}

\usepackage{times}
\usepackage{latexsym}
\usepackage[T1]{fontenc}
\usepackage{microtype}
\usepackage{inconsolata}

\usepackage{graphicx}
\usepackage{amsmath,amssymb,amsthm}
\usepackage{booktabs}
\usepackage{multirow}
\usepackage{colortbl}
\usepackage{array}
\usepackage{enumitem}
\usepackage{algorithm}
\usepackage[noend]{algpseudocode}
\usepackage[most]{tcolorbox}

\newtheorem{proposition}{Proposition}

\definecolor{ppcoRow}{HTML}{ECFDF5}
\definecolor{grpGray}{HTML}{F1F5F9}
\definecolor{sigGreen}{HTML}{047857}
\definecolor{sigGray}{HTML}{64748B}
\definecolor{ppcoHeader}{HTML}{374151}
\definecolor{ppcoBorder}{HTML}{64748B}
\definecolor{ppcoTeal}{HTML}{0F766E}
\definecolor{ppcoBlue}{HTML}{1D4ED8}
\definecolor{ppcoRed}{HTML}{B91C1C}
\definecolor{ppcoAmber}{HTML}{B45309}
\definecolor{ppcoPink}{HTML}{BE185D}

\newtcolorbox{ppcocasebox}[1]{
  enhanced,
  colback=white, colframe=ppcoBorder,
  colbacktitle=ppcoHeader, coltitle=white,
  fonttitle=\bfseries\scriptsize,
  title={#1},
  boxrule=0.7pt, arc=2pt,
  left=5pt, right=5pt, top=3.5pt, bottom=3.5pt,
  toptitle=2.5pt, bottomtitle=2.5pt
}

\newcommand{\ppco}{\textsc{PPCO}}
\newcommand{\cmark}{\textcolor{sigGreen}{\checkmark}}
\newcommand{\xmark}{\textcolor{ppcoRed}{$\times$}}

\title{Privacy-Preserving Edge-Cloud Agent Collaboration through Commitment-Boundary Verification}

\author{
  Tao Huang$^{1}$ \quad
  Guosen Wu$^{1}$ \quad
  Yibo Liu$^{1}$ \\
  \bfseries Xu Yang$^{2}$ \quad
  Guolong Zheng$^{1}$ \quad
  Chen Hou$^{1}$ \\[4pt]
  $^{1}$School of Computer and Big Data, Minjiang University \\
  $^{2}$School of Computer and Security Engineering, Minjiang University
}

\begin{document}
\maketitle

\input{sections/00_abstract}
\input{sections/01_intro}
\input{sections/02_problem}
\input{sections/03_method}
\input{sections/04_setup}
\input{sections/05_experiments}
\input{sections/06_related_work}
\input{sections/07_conclusion}

\bibliography{references}

\clearpage
\appendix
\onecolumn
\raggedbottom
\setcounter{table}{0}
\renewcommand{\thetable}{A\arabic{table}}
\setcounter{figure}{0}
\renewcommand{\thefigure}{A\arabic{figure}}
\input{sections/08_appendix}

\end{document}

%% file: sections/00_abstract.tex
\begin{abstract}
Tool-augmented agents acting on private user records under complex policies face a sharp tension between cloud privacy exposure and standalone edge policy errors. Existing privacy-preserving frameworks adopt redacted cloud planning, inducing a structural deadlock. Removing sensitive entities and temporal cues blinds remote planners to relational semantics, whereas maintaining multi-turn coherence requires persistent aliases that expose linkable entity graphs to an honest-but-curious provider. Keeping plaintext local also defeats uncertainty routing because compact edge models exhibit silent overconfidence, yet routine read-only queries execute reliably while policy violations concentrate at commitment boundaries. Exploiting unidirectional privacy asymmetry, we propose Privacy-Preserving Control Offloading, a control-to-local paradigm where the edge retains plaintext execution authority while a stateless cloud critic audits only committal drafts over per-call randomized aliases, relation-preserving abstractions, and a fail-closed barrier, downlinking compact conditional branches resolved locally after rolling back polluted draft reasoning. Across diverse policy domains and external tool suites without domain engineering, our framework markedly surpasses redacted cloud planning, matches plaintext cloud reliability with far fewer remote calls, eliminates direct literal disclosure and cross-call alias linkability without a privacy utility tax, resists frontier inference attacks, and substantially accelerates edge execution.
\end{abstract}

%% file: sections/01_intro.tex
\section{Introduction}
\label{sec:intro}

Interactive tool-augmented agents increasingly execute personal workflows combining sensitive user records with intricate business rules \citep{yao2023react,schick2023toolformer,yao2025taubench,barres2026tau2}. Cloud execution offers strong policy adherence yet exposes raw identities, financial records, and behavioral histories to external providers, violating contextual integrity \citep{nissenbaum2004ci,mireshghallah2024confaide,shao2024privacylens}. Standalone edge models keep data local and handle routine queries smoothly, yet still commit costly policy violations when multiple constraints interact on high-stakes actions \citep{he2026vitabench,patil2025bfcl}.

\begin{figure*}[t]
\centering
\includegraphics[width=0.98\textwidth]{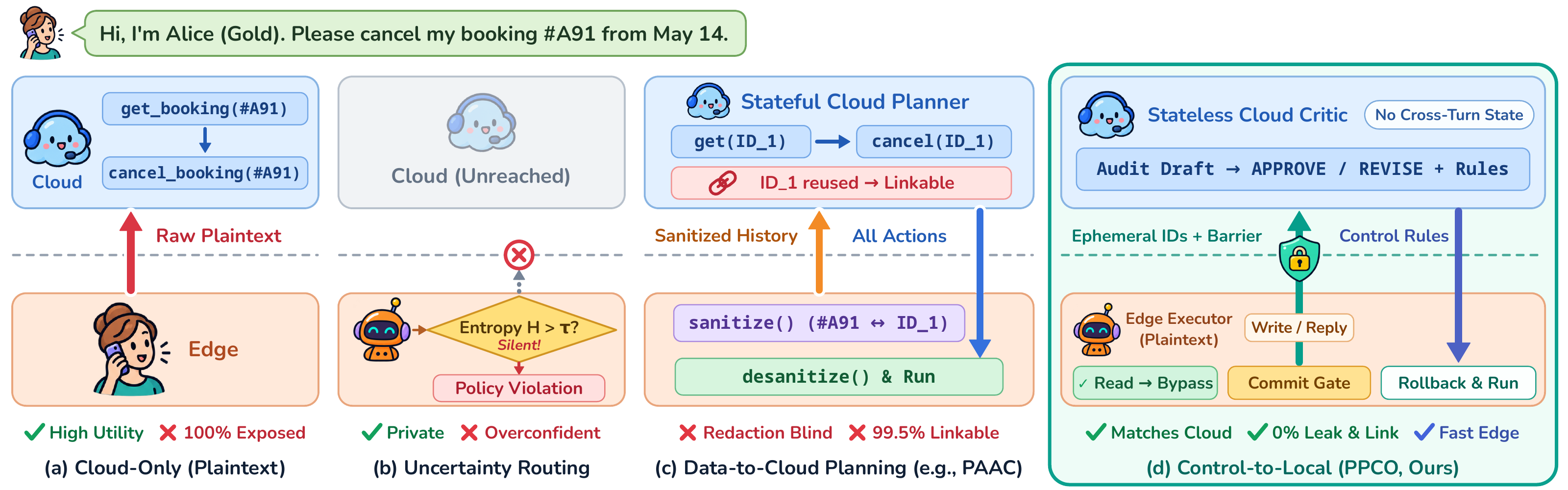}
\caption{Four edge-cloud paradigms. (a)~\textsc{Cloud-Only} exposes raw data. (b)~Uncertainty routing misses silent overconfident errors. (c)~Data-to-cloud planning \citep{yuan2026paac} enters a redaction-coherence deadlock of semantic blindness and persistent linkability. (d)~Control-to-local verification (\ppco{}, ours) keeps plaintext local and audits only committal drafts over fresh ephemeral handles.}
\label{fig:paradigm_comparison}
\end{figure*}

Prior privacy-preserving frameworks adopt data-to-cloud planning, redacting sensitive spans on the edge and delegating multi-step action synthesis to a remote planner \citep{yuan2026paac,siyan2025papillon,zhan2026prism,chowdhury2026preempt}. As shown in Figure~\ref{fig:paradigm_comparison}, placing planning in a redacted cloud induces a structural coupling deadlock. Generating grounded tool calls depends on exact entity bindings and temporal cues, so aggressive redaction causes semantic blindness that degrades policy reasoning. Meanwhile, tracking recurring records across turns forces persistent aliases throughout a session, exposing a linkable entity graph to an honest-but-curious provider even when raw literals are hidden \citep{staab2024beyond}. Indeed, our evaluation shows that redacted cloud planning drops below standalone edge execution on policy-intensive tasks, suffers frequent trajectory breakdowns on complex multi-application suites, and allows a frontier adversary to recover real cross-turn entity links.

Keeping plaintext execution local and escalating only under model uncertainty appears attractive \citep{chen2024frugalgpt,ding2024hybridllm,ong2025routellm,aggarwal2024automix}, yet modern edge reasoning models suffer from silent overconfidence \citep{kuhn2023semantic,xiong2024uncertainty,farquhar2024hallucinations,wen2025abstention}. When violating subtle policies, local models rarely exhibit elevated entropy or hesitation, defeating confidence routing on critical errors. Our diagnosis uncovers a complementary action-space structure. Routine read-only queries execute reliably on the edge, whereas policy violations concentrate at commitment boundaries including state mutations, escalations, and assertive user replies. Gating collaboration by generic tool effect semantics therefore skips most exploratory steps while intercepting high-stakes decisions before execution.

We invert edge-cloud collaboration from data-to-cloud planning to control-to-local verification through Privacy-Preserving Control Offloading, or \ppco{}. Unlike redacted trajectory synthesis, auditing a concrete local draft against public rules requires only single-step relational invariants such as schema types, numeric balances, and coarse temporal ordering. Because verification is stateless across turns, each audit uses freshly randomized ephemeral aliases with relation-preserving abstractions behind a fail-closed barrier, eliminating direct literal disclosure and cross-call alias linkability by construction. Exploiting unidirectional privacy asymmetry, whenever a rule hinges on a masked attribute, the cloud downlinks compact conditional branches resolved directly over local plaintext, and on revision the edge rolls back polluted draft reasoning before single-step regeneration. Strikingly, tightening privacy to ephemeral projection incurs no utility tax and yields higher accuracy across the privacy ladder, consistent with removing distracting raw details, while outperforming local self-critique in latency and structured reliability \citep{huang2024selfcorrect}.

Decoupling execution from verification further yields epistemic compute redistribution. Once a stateless cloud critic absorbs policy auditing, heavy local chain-of-thought deliberation becomes largely redundant \citep{chen2025overthinking,sui2025stopoverthinking}, allowing non-thinking edge execution to run substantially faster while matching plaintext cloud accuracy. Because \ppco{} depends purely on public tool semantics without domain rules, the identical architecture transfers unmodified across diverse service domains, multi-application external benchmarks, and consumer edge hardware. In summary, we expose the redaction-coherence deadlock and commitment-boundary localization law, introduce the domain-agnostic \ppco{} framework achieving zero direct disclosure and zero cross-call alias linkability without a privacy utility tax, and demonstrate epistemic compute redistribution across benchmarks, frontier inference audits, fast-edge regimes, and consumer hardware.

%% file: sections/02_problem.tex
\section{Problem Analysis and Empirical Motivation}
\label{sec:problem}

We formalize the edge-cloud privacy setting, establish why redacted cloud planning enters a structural deadlock, and contrast confidence-space uncertainty against action-space error localization.

\subsection{Setup and Unidirectional Privacy Asymmetry}
\label{sec:setup_formal}

Consider a multi-turn tool-augmented agent operating over history $h_t = (X_{\mathrm{priv}}^{(\le t)}, X_{\mathrm{pub}}^{(\le t)})$ under public policy $\Pi$ and typed tool interface $\mathcal{T}$, where $X_{\mathrm{priv}}^{(\le t)}$ spans nine sensitive categories $\mathcal{C}_{\mathrm{priv}}$ (Appendix~\ref{app:taxonomy}, Table~\ref{tab:app_privacy_taxonomy}). A trusted edge executor $\pi_{\mathrm{edge}}$ accesses plaintext $h_t$, whereas an honest-but-curious cloud $f_{\mathrm{cloud}}$ sees only uplinks $Z_{1:M} = (z_1, \dots, z_M)$. Following contextual integrity \citep{nissenbaum2004ci,shao2024privacylens} and inference auditing \citep{staab2024beyond}, uplinks must guarantee:
(1)~\emph{Zero Direct Disclosure}, $\mathrm{LiteralMatch}(v, z_m) = 0$ for all $m$ and $v \in X_{\mathrm{priv}}^{(\le t_m)}$;
(2)~\emph{Zero Cross-Call Linkability}, $\mathrm{Alias}(z_m) \cap \mathrm{Alias}(z_{m'}) = \emptyset$ for $m \neq m'$; and
(3)~\emph{Inference Resistance}, suppressing adversarial PII attribute or entity-link recovery over $Z_{1:M}$.
Crucially, this setting obeys \textbf{unidirectional privacy asymmetry}: privacy constrains strictly the uplink ($\pi_{\mathrm{edge}} \to f_{\mathrm{cloud}}$), whereas downlink control ($f_{\mathrm{cloud}} \to \pi_{\mathrm{edge}}$) is unrestricted because $\pi_{\mathrm{edge}}$ already holds plaintext $h_t$.

\subsection{The Redaction--Coherence Deadlock}
\label{sec:deadlock}

Data-to-cloud planners \citep{yuan2026paac} sanitize $h_t$ via $\Phi$ and delegate synthesis $a_t \sim f_{\mathrm{cloud}}(\Phi(h_t), \Pi, \mathcal{T})$ remotely (proof sketches in Appendix~\ref{app:proofs}).

\begin{proposition}[Generation--Verification Gap]
\label{prop:entropy_gap}
For any redaction $\Phi$ removing $X_{\mathrm{priv}}$, action synthesis incurs high conditional entropy $H(a_t^* \mid \Phi(h_t), \Pi) \gg H(a_t^* \mid h_t, \Pi)$. Whenever projection $\Phi_t$ preserves the single-step relational invariants governing compliance, verifying a local draft $\hat{a}_t \sim \pi_{\mathrm{edge}}(h_t)$ reduces to $y_t \in \{\textnormal{\textsc{Approve}}, \textnormal{\textsc{Revise}}\}$ with $H(y_t \mid \Phi_t(h_t, \hat{a}_t), \Pi) \approx H(y_t \mid h_t, \hat{a}_t, \Pi)$; when compliance hinges on a masked attribute, verification reduces to a compact conditional branch checklist resolved over local plaintext.
\end{proposition}

\begin{proposition}[Stateless Zero-Linkability]
\label{prop:zero_link}
Stateful cloud planning requires persistent aliases $\psi_1 = \dots = \psi_T$, exposing $I(G_{\mathrm{ent}}; Z_{1:M}) > 0$. Because single-step verification is stateless across turns, fresh per-call bijections $\xi_m$ drawn from an 11-digit namespace with collision-free assignment eliminate cross-call alias reuse ($\mathrm{Alias}(z_m) \cap \mathrm{Alias}(z_{m'}) = \emptyset$) without harming relational fidelity.
\end{proposition}

\subsection{Silent Overconfidence vs.\ Commitment Localization}
\label{sec:motivation_diagnosis}

\begin{figure}[t]
\centering
\includegraphics[width=\columnwidth]{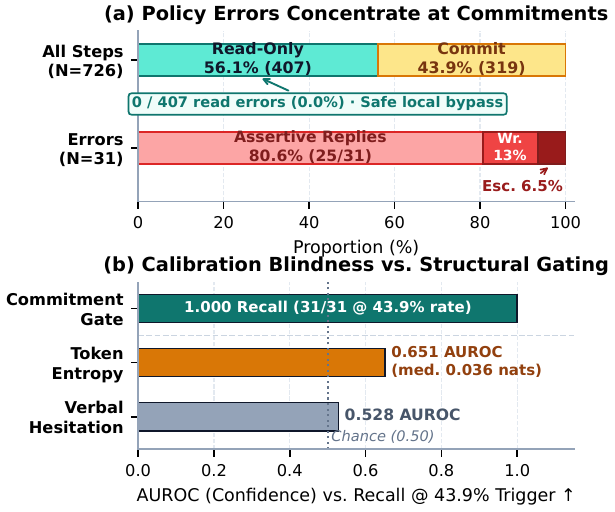}
\caption{Diagnosis over 726 edge steps (\texttt{Qwen3.5-9B} on \textsc{Airline}, 31 policy errors). (a)~56.1\% read-only queries incur \textbf{0.0\%} error (0/407), while \textbf{100\%} of errors occur at commitment boundaries. (b)~Confidence signals (AUROC) fail under silent overconfidence, whereas Commitment Gating reaches 1.000 recall at 43.9\% trigger rate.}
\label{fig:motivation}
\end{figure}

Auditing 726 native trajectory steps of \texttt{Qwen3.5-9B} on $\tau^2$-Bench \textsc{Airline}---independently adjudicating all steps including read-only queries, mutations, escalations, and replies for policy, authorization, or receipt violations (31 verified errors)---contrasts confidence space against action space (Figure~\ref{fig:motivation}). In confidence space, edge models exhibit \textbf{silent overconfidence} \citep{kuhn2023semantic,xiong2024uncertainty,farquhar2024hallucinations,wen2025abstention}: verbal hesitation achieves near-chance AUROC (0.528) and token entropy reaches only 0.651 (median error entropy 0.036 nats, minimum $3.2 \times 10^{-4}$). In action space, however, \textbf{407 read-only queries (56.1\%) incur zero policy errors (0.0\%)}, while \textbf{all 31 violations (100\%)} concentrate at \textbf{commitment boundaries}: assertive user replies (80.6\%), external state mutations (12.9\%), and human escalations (6.5\%). Generic tool-effect gating thus bypasses over half of all steps while intercepting high-stakes errors pre-execution.

%% file: sections/03_method.tex
\section{Method: Privacy-Preserving Control Offloading}
\label{sec:method}

\begin{figure*}[t]
\centering
\includegraphics[width=0.90\textwidth]{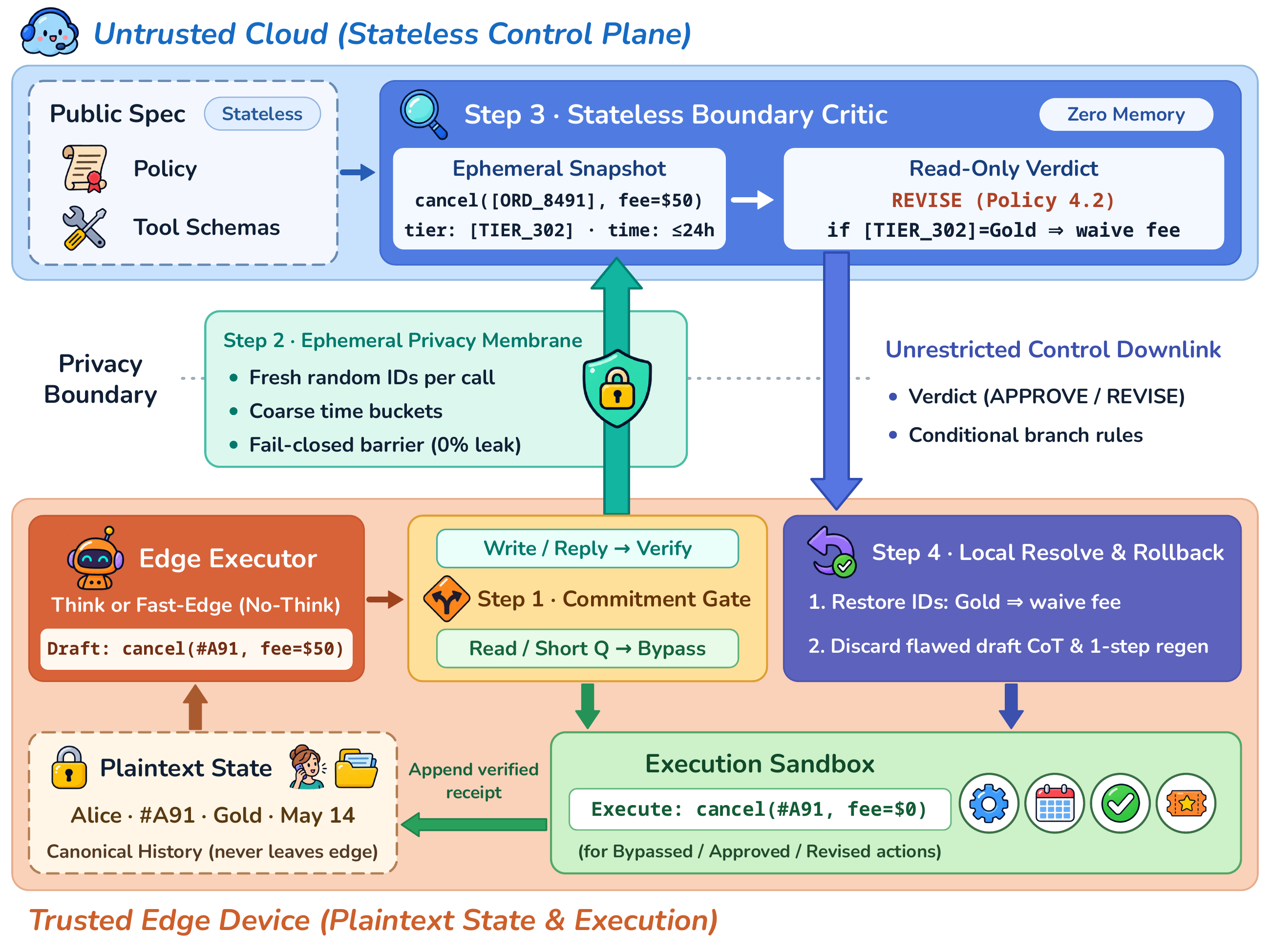}
\caption{Four-step \ppco{} architecture: (1)~local plaintext execution with read-only bypass via the Commitment Gate; (2)~Stateless Ephemeral Privacy Membrane (fresh random aliases, coarse temporal abstractions, fail-closed verification); (3)~read-only cloud verification with conditional branches for masked attributes; (4)~local handle resolution, polluted-reasoning rollback on \textsc{Revise}, and bounded single-step regeneration.}
\label{fig:architecture}
\end{figure*}

We introduce \textbf{Privacy-Preserving Control Offloading (\ppco{})}, a domain-agnostic architecture inverting edge-cloud collaboration into stateless \emph{control-to-local verification} (Figure~\ref{fig:architecture}, Table~\ref{tab:problem_mechanism_map}, Algorithm~\ref{alg:ppco}). Inspired by asymmetric draft-then-verify inference \citep{leviathan2023speculative} and control-data separation \citep{debenedetti2026camel}, \ppco{} elevates verification to the semantic action level across an untrusted privacy boundary.

\begin{table}[t]
\centering
\renewcommand{\arraystretch}{0.92}
\resizebox{\columnwidth}{!}{%
\begin{tabular}{@{}ll@{}}
\toprule
\textbf{Core Problem} & \textbf{\ppco{} Mechanism} \\
\midrule
\rowcolor{grpGray}\multicolumn{2}{c}{\textit{Boundary Selection \& State Isolation}} \\
P2: Silent overconfidence (AUROC 0.651) & Deterministic Commitment Gate (\S\ref{sec:gate}) \\
P2: Read-only cloud tax (56.1\% steps) & Zero-cloud local read bypass (\S\ref{sec:gate}) \\
\rowcolor{grpGray}\multicolumn{2}{c}{\textit{Privacy Membrane \& Control Downlink}} \\
P1: Redaction blindness under masking & Plaintext exec + coarse temporal (\S\ref{sec:membrane}) \\
P3: Hidden attributes in policy clauses & Conditional branch downlink (\S\ref{sec:downlink}) \\
P1/P3: Persistent handle linkability & Ephemeral aliases + fail-closed gate (\S\ref{sec:membrane}) \\
\rowcolor{grpGray}\multicolumn{2}{c}{\textit{Edge--Cloud Compute Efficiency}} \\
P4: Heavy local CoT latency \& tokens & \textsc{Fast-Edge} + sparse cloud critic (\S\ref{sec:fast_edge_method}) \\
\bottomrule
\end{tabular}}
\caption{Challenges (P1--P4) mapped to \ppco{} mechanisms.}
\label{tab:problem_mechanism_map}
\end{table}

\subsection{Epistemic vs.\ Committal Action Gating}
\label{sec:gate}

Using only public tool mutation semantics in $\mathcal{T}$, \ppco{} partitions $\mathcal{A} = \mathcal{A}_{\mathrm{epistemic}} \sqcup \mathcal{A}_{\mathrm{commit}}$ via a zero-domain-rule boundary gate:
\begin{equation}
\label{eq:gate}
g_{\mathrm{commit}}(\hat{a}_t) =
\begin{cases}
0 & \text{if } \hat{a}_t \in \mathcal{A}_{\mathrm{read}} \cup \mathcal{A}_{\mathrm{clarify}}, \\
0 & \text{if } m_t \ge B_{\max}, \\
1 & \text{otherwise},
\end{cases}
\end{equation}
where $\mathcal{A}_{\mathrm{read}}$ denotes read-only tool queries, $\mathcal{A}_{\mathrm{clarify}}$ denotes brief non-assertive clarifying questions with no numeric, policy, or completion claims, and $m_t < B_{\max}$ caps per-episode audits (operational thresholds in Appendix~\ref{app:taxonomy}). Routine epistemic steps run locally at zero cloud cost, while every state write, escalation, and substantive reply within budget is audited pre-execution.

\subsection{Stateless Ephemeral Privacy Membrane}
\label{sec:membrane}

When $g_{\mathrm{commit}}(\hat{a}_t) = 1$, \ppco{} constructs a stateless uplink snapshot $z_t = \Phi_t(h_t, \hat{a}_t; \xi_t)$ via three abstractions (full nine-category specification in Appendix~\ref{app:taxonomy}, Table~\ref{tab:app_privacy_taxonomy}):

\paragraph{Stateless Ephemeral Aliasing.}
Each audit $m$ samples an independent cryptographic bijection $\xi_m \perp \xi_{<m}$ replacing every sensitive span with a typed random alias scoped strictly to request $m$. Discarding $\xi_m$ immediately enforces 0.00\% cross-call and cross-task linkability while preserving exact intra-step co-reference.

\paragraph{Relation-Preserving Projection.}
$\Phi_t$ recursively projects structured dialogue and tool receipts while preserving public schema keys, enumerations, and non-sensitive quantities. Every private timestamp $\tau_i$ maps onto a literal-free partial order:
\begin{equation}
\label{eq:temporal}
\Phi_{\mathrm{time}}(\tau_i) = (\mathrm{pol}, \mathrm{rec}, \mathrm{rank}, \mathrm{day})(\tau_i),
\end{equation}
encoding polarity relative to now (\textsc{Past}, \textsc{Present}, \textsc{Future}), a coarse recency bucket ($\le 24$h, 1--7d, 7--30d, $>30$d), chronological rank, and same-day equivalence class, while masking compound date spans atomically to prevent partial fragments.

\paragraph{Fail-Closed Egress Verification.}
Before network release, a deterministic verifier inspects serialized outbound payloads (exempting only byte-exact public policy and tool schemas) to certify zero raw sensitive literals, unregistered aliases, or unresolved date fragments, blocking egress and falling back safely to $\hat{a}_t$ on any anomaly (two-pass procedure in Appendix~\ref{app:taxonomy}).

\subsection{Conditional Branch Downlink and Rollback}
\label{sec:downlink}

The stateless cloud critic $f_{\mathrm{cloud}}(\Pi, \mathcal{T}, z_t)$ serves strictly as a read-only auditor returning a schema-constrained verdict (\textsc{Approve} or \textsc{Revise}) with a policy citation, concrete defect summary, and recommended next step; it never synthesizes tool calls (verbatim prompt and schema in Appendix~\ref{app:prompt}, Figure~\ref{fig:appendix_critic_prompt}). Exploiting unidirectional privacy asymmetry, whenever a rule depends on a masked attribute $x$, $f_{\mathrm{cloud}}$ downlinks a compact conditional branch checklist $\{(c_k(x) \Rightarrow r_k)\}$ resolved directly over local plaintext. Unapproved drafts $(\hat{a}_t, r_t)$ never enter $h_t$: upon \textsc{Revise}, the edge restores aliases via $\xi_t^{-1}$, discards both $\hat{a}_t$ and polluted reasoning $r_t$, injects the concise critique at recency distance~0, and executes a bounded single-step regeneration, overcoming same-model self-correction limits \citep{huang2024selfcorrect,gou2024critic}.

\begin{algorithm}[t]
\caption{Control-to-Local Verification}
\label{alg:ppco}
\scriptsize
\begin{algorithmic}[1]
\Require Plaintext $h_t$, public $(\Pi, \mathcal{T})$, $\pi_{\mathrm{edge}}$, $f_{\mathrm{cloud}}$, budget $B_{\max}$.
\State $(\hat{a}_t, r_t) \leftarrow \pi_{\mathrm{edge}}(h_t, \Pi, \mathcal{T})$ \Comment{Plaintext draft}
\If{$g_{\mathrm{commit}}(\hat{a}_t, \mathcal{T}, B_{\max}) = 0$} \Return $\textsc{Dispatch}(\hat{a}_t)$ \EndIf
\State Sample $\xi_t \perp \xi_{<t}$; $z_t \leftarrow \Phi_t(h_t, \hat{a}_t; \xi_t)$
\If{$\neg \textsc{EgressVerify}(z_t, X_{\mathrm{priv}}^{(\le t)})$} \Return $\textsc{Dispatch}(\hat{a}_t)$ \EndIf
\State $v_t \leftarrow f_{\mathrm{cloud}}(\Pi, \mathcal{T}, z_t)$ \Comment{Stateless read-only audit}
\If{$v_t.\text{verdict} = \textsc{Revise}$}
  \State $c_t \leftarrow \textsc{RestoreAliases}(v_t.\text{critique}, \xi_t^{-1})$
  \State Discard $(\hat{a}_t, r_t)$; $a_t^{\mathrm{rev}} \leftarrow \pi_{\mathrm{edge}}(h_t \oplus_{\mathrm{dist}=0} c_t, \Pi, \mathcal{T})$
  \State \Return $\textsc{Dispatch}(\textsc{Valid}(a_t^{\mathrm{rev}}) \;?\; a_t^{\mathrm{rev}} : \hat{a}_t)$
\EndIf
\State \Return $\textsc{Dispatch}(\hat{a}_t)$
\end{algorithmic}
\end{algorithm}

\subsection{Epistemic Compute Redistribution}
\label{sec:fast_edge_method}

Delegating policy verification off-device frees the edge from verbose local chains of thought: disabling on-device thinking (\textsc{Fast-Edge}) paired with \ppco{} runs $>2\times$ faster while preserving or surpassing full-thinking reliability (\S\ref{sec:fast_edge}). Figure~\ref{fig:running_example_airline41} contrasts \ppco{} against \textsc{PAAC-Proxy} on \textsc{Airline} Task~41.

\begin{figure}[t]
\begin{ppcocasebox}{Running Example: Redaction Blindness vs.\ \ppco{} (\textsc{Airline} 41)}
\scriptsize
\textcolor{ppcoPink}{\textit{User (Plaintext):}} ``Cancel all upcoming reservations with one passenger.'' Receipts hold an already-flown booking (\textsc{Past}) and an upcoming Basic Economy ticket booked $>24$h ago without insurance.

\vspace{1.5pt}\hrule\vspace{1.5pt}
\textcolor{ppcoRed}{\textbf{\xmark\ \textsc{PAAC-Proxy} (13 calls, 99.2\% link):}} Opaque date placeholders hide temporal order; cloud illegally cancels the past flight $\rightarrow$ \textbf{Fail}.

\vspace{1.5pt}
\textcolor{ppcoTeal}{\textbf{\cmark\ \ppco{} (4 calls, 0\% link):}} Runs 12 reads locally (0 cloud). Coarse temporal projection flags the past flight and 1--7d booking age; critic issues \textsc{Revise}; next audit rotates all aliases (0\% overlap) $\rightarrow$ \textbf{Pass} (0/60 disclosures).
\end{ppcocasebox}
\caption{\textsc{Airline} Task~41 contrast (full trace: Appendix~\ref{app:cases}, Figure~\ref{fig:case_f1_airline41}).}
\label{fig:running_example_airline41}
\end{figure}

%% file: sections/04_setup.tex
\section{Experimental Setup}
\label{sec:setup}

Complete model revisions, serving engines, decoding settings, seeds, gating thresholds, and the nine-category privacy taxonomy appear in Appendix~\ref{app:setup} (Tables~\ref{tab:app_setup}--\ref{tab:app_privacy_taxonomy}) and Appendix~\ref{app:prompt} (Figure~\ref{fig:appendix_critic_prompt}).

\paragraph{Benchmarks (338 Tasks).}
We evaluate all three official \textbf{$\tau^2$-Bench} domains \citep{barres2026tau2,yao2025taubench} (278 tasks: \textsc{Airline} 50, \textsc{Retail} 114, \textsc{Telecom} 114; held-out \textsc{Test100}) and zero-modification external transfer on \textbf{VITA-Bench English} \citep{he2026vitabench} (60 tasks / 180 runs: 20-tool \textsc{Delivery30} and 66-tool \textsc{Cross30}).

\paragraph{Backbones and Regimes.}
The edge executor is \texttt{Qwen3.5-9B} \citep{yang2025qwen3} via vLLM \citep{kwon2023vllm} in standard \textsc{Thinking} and non-thinking \textsc{Fast-Edge} modes, with consumer replication on an Apple Silicon M5 Pro laptop via MLX \citep{hannun2023mlx} (Appendix~\ref{app:mlx}). Cloud critic and cloud baselines use \texttt{DeepSeek-Flash}; user simulators and the passive inference adversary use \texttt{DeepSeek-V4-Pro} \citep{deepseek2024v3,deepseek2025r1}.

\paragraph{Baselines, Ablations, and Metrics.}
We compare \ppco{} against \textsc{Local-Only}, \textsc{PAAC-Proxy} \citep{yuan2026paac,mendels2018presidio}, and raw \textsc{Cloud-Only}. Because published PAAC flattens $\tau^2$-Bench into single-turn prompts and removes interactive confirmation clauses and user-simulator evaluation, \textsc{PAAC-Proxy} evaluates data-to-cloud redacted planning directly on the unmodified official multi-turn protocols under matched cloud models and nine-category masking (exact specification and codebase comparison in Appendix~\ref{app:paac_proxy}). We ablate the privacy membrane ladder (\textsc{Raw} $\to$ \textsc{PII-Only} $\to$ \textsc{Opaque} $\to$ \textsc{Ephemeral}) and critic placement (cloud vs.\ \textsc{Local Self-Critic}); periodic scheduling appears in Appendix~\ref{app:periodic}. We report official success, completion, and rubrics, nine-category disclosure, handle linkability, date fragments, inference hits, latency, tokens, and API costs (exact McNemar tests and Wilson 95\% CIs in Appendix~\ref{app:full_stats}).

%% file: sections/05_experiments.tex
\section{Experiments}
\label{sec:experiments}

\subsection{Main Three-Domain Results (\texorpdfstring{$\tau^2$}{tau2}-Bench)}
\label{sec:main_results}

\begin{table*}[t]
\centering
\renewcommand{\arraystretch}{0.92}
\resizebox{\textwidth}{!}{%
\begin{tabular}{lccccccccc}
\toprule
\textbf{Method} & \textbf{\textsc{Airline}} & \textbf{\textsc{Retail}} & \textbf{\textsc{Telecom}} & \textbf{\textsc{Test100}} & \textbf{Macro} & \textbf{Direct Discl.} $\downarrow$ & \textbf{Linkability} $\downarrow$ & \textbf{Cloud} $\downarrow$ & \textbf{Cost} $\downarrow$ \\
 & (50) $\uparrow$ & (114) $\uparrow$ & (114) $\uparrow$ & (Held-out) $\uparrow$ & (3-Dom) $\uparrow$ & (9-Cat Exact) & (Same-Task) & \textbf{Calls} & (USD) \\
\midrule
\rowcolor{grpGray}\multicolumn{10}{c}{\textit{Single-Device \& Privacy-Preserving Two-Agent Collaboration}} \\
\textsc{Local-Only} & 82.0\% & 86.8\% & 98.2\% & 88.0\% & 89.0\% & -- & -- & 0 & -- \\
\textsc{PAAC-Proxy} & 60.0\% & 78.9\% & 91.2\% & 79.0\% & 76.7\% & 18/6,938 (0.26\%) & 99.5\% & 3,763 & \$14.89 \\
\rowcolor{ppcoRow}\textbf{\ppco{} (Ours)} & \textbf{88.0\%} & 84.2\% & \textbf{99.1\%}$^\dagger$ & \textbf{91.0\%} & \textbf{90.4\%}$^\dagger$ & \textbf{0/7,690 (0.00\%)} & \textbf{0.00\%} & \textbf{1,745} & \textbf{\$12.36} \\
\midrule
\rowcolor{grpGray}\multicolumn{10}{c}{\textit{Unprotected Plaintext Upper Bound}} \\
\textsc{Cloud-Only} (\textit{raw}) & 86.0\% & \textbf{89.5\%} & 93.0\% & 87.0\% & 89.5\% & 100.0\% & -- & 3,675 & \$14.12 \\
\bottomrule
\end{tabular}}
\caption{Main $\tau^2$-Bench results (278 tasks). \ppco{} beats \textsc{PAAC-Proxy} by \textbf{+13.7\,pp} Macro ($p=1.75\times 10^{-4}$, $+41/{-}13$) with 0/7,690 disclosure, 0/50,241 linkability, 0 date fragments, and $-$53.6\% calls. $^\dagger$Excludes 1 unscored \textsc{Telecom} training task (full-278: 98.2\% / 90.2\% Macro). Full splits, CIs, McNemar matrices, and token/USD ledgers: Appendix~\ref{app:full_stats} (Tables~\ref{tab:app_full_splits}--\ref{tab:app_cost_tokens}).}
\label{tab:main_three_domain}
\end{table*}

\begin{figure}[t]
\centering
\includegraphics[width=\columnwidth]{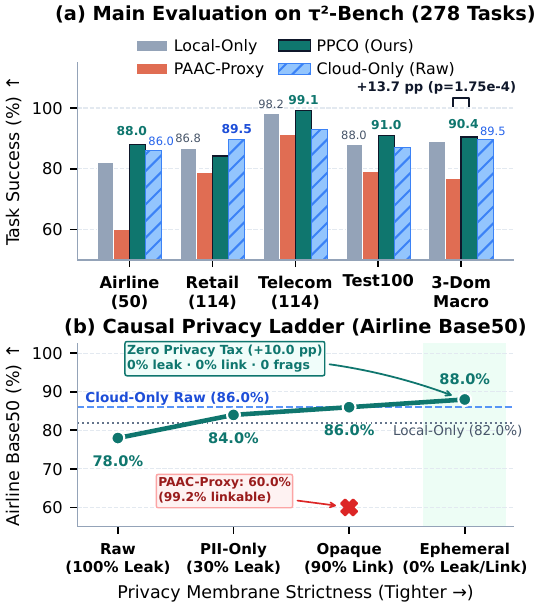}
\caption{(a)~$\tau^2$-Bench accuracy (278 tasks): \ppco{} beats \textsc{PAAC-Proxy} in every domain and leads raw \textsc{Cloud-Only} on \textsc{Test100} (91.0\% vs.\ 87.0\%). (b)~Causal privacy ladder on \textsc{Airline}: tightening privacy gains \textbf{+10.0\,pp} (\emph{zero privacy tax}) while eliminating leakage and linkability.}
\label{fig:main_and_ladder}
\end{figure}

Table~\ref{tab:main_three_domain} and Figure~\ref{fig:main_and_ladder}(a) verify the redaction--coherence deadlock and its resolution. Redaction degrades \textsc{PAAC-Proxy} to 76.7\% Macro (12.3\,pp below \textsc{Local-Only} at 89.0\%, collapsing to 60.0\% on \textsc{Airline} and 45.0\% on \textsc{Test20}), while persistent aliases induce \textbf{99.5\%} linkability and 18 literal disclosures over 3,763 remote calls. \ppco{} achieves \textbf{90.4\%} Macro (\textbf{+13.7\,pp} vs.\ \textsc{PAAC-Proxy}, $p=1.75\times 10^{-4}$, $+41/{-}13$) and \textbf{91.0\%} on \textsc{Test100} (+12.0\,pp vs.\ \textsc{PAAC-Proxy}, $p=0.0169$; +4.0\,pp vs.\ raw \textsc{Cloud-Only}), enforcing \textbf{0/7,690 (0.00\%)} disclosure, \textbf{0/50,241 (0.00\%)} linkability, and \textbf{0} date fragments. Bypassing safe reads cuts cloud calls by \textbf{53.6\%} (1,745 vs.\ 3,763), cloud input tokens by \textbf{47.7\%}, and agent/critic cloud spend by \textbf{22.9\%} (\$8.27 vs.\ \$10.73; Appendix~\ref{app:full_stats}, Table~\ref{tab:app_cost_tokens}). On \textsc{Retail}, \textsc{Fast-Edge} \ppco{} lifts 84.2\% to 89.5\%, matching raw \textsc{Cloud-Only} (\S\ref{sec:fast_edge}).

\subsection{Causal Ablations: Zero Privacy Tax and Critic Placement}
\label{sec:ablations}

\begin{table*}[t]
\centering
\renewcommand{\arraystretch}{0.92}
\resizebox{\textwidth}{!}{%
\begin{tabular}{lcccccccc}
\toprule
\textbf{Variant (\textsc{Airline} Base50)} & \textbf{ALL} $\uparrow$ & \textbf{Test20} $\uparrow$ & \textbf{9-Cat Discl.} $\downarrow$ & \textbf{Link. (Same/Cross)} $\downarrow$ & \textbf{Date Frag.} $\downarrow$ & \textbf{Calls/Task} $\downarrow$ & \textbf{Edge Wall} $\downarrow$ & \textbf{Invalid JSON} $\downarrow$ \\
\midrule
\rowcolor{grpGray}\multicolumn{9}{c}{\textit{Reference Baselines}} \\
\textsc{Local-Only} & 82.0\% & 85.0\% & -- & -- & -- & 0.00 & 136.5s & -- \\
\textsc{PAAC-Proxy} & 60.0\% & 45.0\% & 0.0\% & 99.2\% / 100.0\% & 12 & 10.80 & 0.0s & -- \\
\midrule
\rowcolor{grpGray}\multicolumn{9}{c}{\textit{Axis 1: Privacy Membrane Ladder (Proving Zero Privacy Tax)}} \\
\ppco{} $\cdot$ \textsc{Raw} (unredacted) & 78.0\% & 80.0\% & 100.0\% & -- & 0 & 5.82 & 182.0s & 2 (0.7\%) \\
\ppco{} $\cdot$ \textsc{PII-Only} (6-cat) & 84.0\% & 80.0\% & 30.3\% & 0.0\% / 0.0\% & 0 & 5.92 & 193.0s & 4 (1.4\%) \\
\ppco{} $\cdot$ \textsc{Opaque} (static 9-cat) & 86.0\% & \textbf{85.0\%} & 0.0\% & 90.0\% / 95.4\% & 111 & 6.04 & 200.6s & 2 (0.7\%) \\
\rowcolor{ppcoRow}\textbf{\ppco{} $\cdot$ \textsc{Ephemeral} (Full)} & \textbf{88.0\%} & 80.0\% & \textbf{0.0\%} & \textbf{0.0\% / 0.0\%} & \textbf{0} & \textbf{5.28} & 200.1s & 6 (2.3\%) \\
\midrule
\rowcolor{grpGray}\multicolumn{9}{c}{\textit{Axis 2: Critic Placement (Stateless Cloud Critic vs.\ Local Self-Critic)}} \\
\ppco{} $\cdot$ \textsc{Local Self-Critic} & 86.0\% & 80.0\% & 0.0\% & -- & 0 & 0.00 & 464.9s (2.32$\times$) & 39 (14.3\%, 6.5$\times$) \\
\bottomrule
\end{tabular}}
\caption{Causal ablations on \textsc{Airline} Base50 (50/50 scored). \textbf{Axis~1}: tightening privacy yields \textbf{+10.0\,pp} (\emph{zero privacy tax}) with zero disclosure, linkability, and date fragments. \textbf{Axis~2}: stateless cloud verification beats \textsc{Local Self-Critic} (+2.0\,pp, 2.32$\times$ faster, 6.5$\times$ fewer malformed verdicts). Periodic auditing comparison: Appendix~\ref{app:periodic} (Table~\ref{tab:app_periodic_audit}, Figure~\ref{fig:app_periodic_audit}).}
\label{tab:airline_ablation}
\end{table*}

Table~\ref{tab:airline_ablation} and Figure~\ref{fig:main_and_ladder}(b) isolate two causal axes on \textsc{Airline} Base50. We step the privacy membrane across four levels: \textsc{Raw} (unredacted plaintext), \textsc{PII-Only} (six PII categories masked), \textsc{Opaque} (all nine categories with persistent placeholders and no temporal relations), and \textsc{Ephemeral} (full \ppco{} with per-call random aliases, coarse temporal abstractions, and fail-closed verification; Appendix~\ref{app:taxonomy}, Table~\ref{tab:app_privacy_taxonomy}).

\paragraph{Axis 1: Zero Privacy Tax.}
Tightening the membrane from \textsc{Raw} (78.0\%) $\to$ \textsc{PII-Only} (84.0\%) $\to$ \textsc{Opaque} (86.0\%) $\to$ \textsc{Ephemeral} (\textbf{88.0\%}) confirms \emph{zero privacy tax}---delivering a monotonic \textbf{+10.0\,pp} directional accuracy lift ($p=0.125$, $+6/{-}1$) at the lowest call rate (5.28/task) while zeroing disclosure (100\% $\to$ 0\%), linkability (90.0\% $\to$ 0\%), and date fragments (111 $\to$ 0), consistent with reduced distraction from raw literals.

\paragraph{Axis 2: Critic Placement.}
Running the same audit on-device (\textsc{Local Self-Critic}) drops accuracy to 86.0\%, slows edge latency by \textbf{2.32$\times$} (464.9s vs.\ 200.1s), and increases malformed verdicts by \textbf{6.5$\times$} (14.3\% vs.\ 2.3\%). Appendix~\ref{app:periodic} further contrasts commitment gating against fixed-interval periodic auditing, confirming both paradigm robustness (88.0\% under both) and why semantic gating is indispensable for pre-write safety (95.5\% overall / 100\% in-cap write coverage vs.\ 33.3\%, 0\% vs.\ 57.8\% read waste, and 2.35$\times$ action-change yield).

\subsection{Empirical Passive Inference Attack Audit}
\label{sec:attack}

\begin{table*}[t]
\centering
\renewcommand{\arraystretch}{0.92}
\resizebox{\textwidth}{!}{%
\begin{tabular}{lcccccc}
\toprule
\textbf{Arm (20 Paired \textsc{Airline} Tasks)} & \textbf{Exact Fact Hit} $\downarrow$ & \textbf{Attr.\ Hit} $\downarrow$ & \textbf{High-Sens.\ PII} $\downarrow$ & \textbf{Date Year/Mo} & \textbf{Payment} & \textbf{Compromised} $\downarrow$ \\
\textit{Adversary: \textnormal{\texttt{DeepSeek-V4-Pro}} (Thinking)} & (Prior $\to$ Trans.) & (Prior $\to$ Trans.) & \textbf{Attr.\ Hits}$^*$ & \textbf{Inferences} & \textbf{Type Prefix} & \textbf{Entity Links} \\
\midrule
\rowcolor{ppcoRow}\textbf{\ppco{} $\cdot$ \textsc{Ephemeral} (Ours)} & 0.00\% $\to$ \textbf{0.93\%} (8/858) & 0.00\% $\to$ 3.62\% (43/1,187) & \textbf{0} & 37 (30y/7m) & 9 & \textbf{0 (0\% reuse)}$^\dagger$ \\
\textsc{PAAC-Proxy} & 0.00\% $\to$ 0.87\% (6/689) & 0.00\% $\to$ 1.68\% (16/950) & \textbf{0} & 14 (14y/0m) & 2 & \textbf{40/394 (10.2\%)} \\
\ppco{} $\cdot$ \textsc{Opaque} & 0.00\% $\to$ 1.22\% (11/900) & 0.00\% $\to$ 1.57\% (20/1,276) & \textbf{0} & 13 (13y/0m) & 7 & 90.0\% static link \\
\bottomrule
\end{tabular}}
\caption{Passive inference attack on 20 paired \textsc{Airline} tasks (\texttt{DeepSeek-V4-Pro}). $^*$High-sensitivity PII attributes (name initials, email domains, payment digits, order IDs, user handles) incur \textbf{0} hits across all arms. $^\dagger$\textsc{PAAC-Proxy} exposes 394 registered persistent same-object alias pairs (\textbf{40/394} breached); \ppco{} registers \textbf{0} persistent cross-call pairs (0/12,846 handle reuse; 111 attacker link guesses hit 0). Full protocol and attribution: Appendix~\ref{app:attack_breakdown}.}
\label{tab:inference_attack}
\end{table*}

Evaluating inferential privacy beyond lexical leakage \citep{staab2024beyond} with \texttt{DeepSeek-V4-Pro} over 20 paired \textsc{Airline} transcripts (Table~\ref{tab:inference_attack}), \ppco{} incurs strictly \textbf{0 hits} across every high-sensitivity PII attribute and matches \textsc{PAAC-Proxy} on exact fact recovery (0.93\% vs.\ 0.87\%, $p=0.90$), while eliminating \textsc{PAAC-Proxy}'s \textbf{40/394 (10.2\%)} compromised cross-turn entity links. All 46 coarse attribute guesses under \ppco{} arise solely from combining the public reference clock with coarse temporal relations (37 year/month inferences) and public payment-category prefixes such as credit or gift card (9 inferences; Appendix~\ref{app:attack_breakdown}).

\subsection{Dual-Domain Fast-Edge Compute Redistribution}
\label{sec:fast_edge}

\begin{figure}[t]
\centering
\includegraphics[width=\columnwidth]{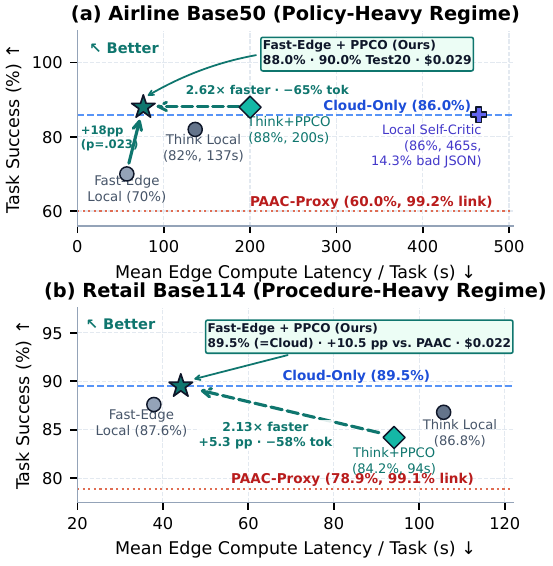}
\caption{Dual-domain \textsc{Fast-Edge} Pareto frontier ($N=164$, pooled \textbf{89.0\%}; full table: Appendix~\ref{app:full_stats}, Table~\ref{tab:app_fast_edge}). (a)~\textsc{Airline}: +18.0\,pp recovery ($p=0.0225$, \textsc{Test20} 90.0\%) at \textbf{2.62$\times$} speedup. (b)~\textsc{Retail}: matches raw \textsc{Cloud-Only} (\textbf{89.5\%}) at \textbf{2.13$\times$} speedup with 0\% leakage and linkability.}
\label{fig:fast_edge_pareto}
\end{figure}

Figure~\ref{fig:fast_edge_pareto} (complete breakdown in Appendix~\ref{app:full_stats}, Table~\ref{tab:app_fast_edge}) validates \textbf{epistemic compute redistribution} across 164 tasks \citep{chen2025overthinking,sui2025stopoverthinking} at \textbf{89.0\% (146/164)} pooled accuracy. On policy-heavy \textsc{Airline} (50), standalone \textsc{Fast-Edge} drops to 70.0\% (65.0\% \textsc{Test20}); adding \ppco{} recovers \textbf{+18.0\,pp} to \textbf{88.0\%} (\textbf{90.0\%} \textsc{Test20}, $p=0.0225$; all 11 rescues invoked \textsc{Revise}, Appendix~\ref{app:cases}, Figure~\ref{fig:case_f2_fast_airline18}) at \textbf{2.62$\times$} faster edge speed (76.4s vs.\ 200.1s, $-$64.8\% tokens, \$0.029/task). On procedure-heavy \textsc{Retail} (114), eliminating local overthinking raises \textsc{Fast-Edge} + \ppco{} to \textbf{89.5\% (102/114)}, matching raw \textsc{Cloud-Only} and beating \textsc{PAAC-Proxy} by \textbf{+10.5\,pp} ($p=0.0227$), at \textbf{2.13$\times$} speedup (44.2s vs.\ 94.1s, $-$58.2\% tokens, \$0.022/task) with 0/2,236 disclosures and 0/10,846 linkability.

\subsection{External Transfer on VITA-Bench and Hardware}
\label{sec:vita}

\begin{figure}[t]
\centering
\includegraphics[width=\columnwidth]{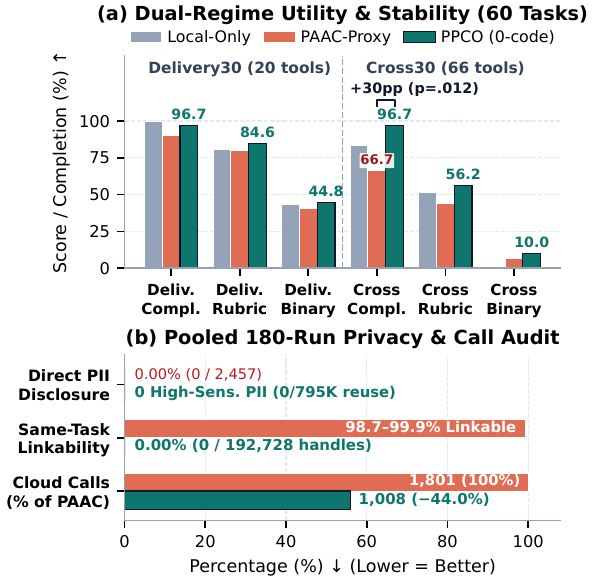}
\caption{Zero-modification VITA-Bench transfer (60 tasks / 180 runs; full table: Appendix~\ref{app:mlx}, Table~\ref{tab:app_vita_full}). (a)~\ppco{} leads \textsc{Delivery30} and sustains 96.7\% completion on 66-tool \textsc{Cross30} (+30.0\,pp, $p=0.0117$). (b)~Pooled audit confirms 0/192,728 linkability, 0/795,272 cross-task reuse, and $-$44.0\% calls.}
\label{fig:vita_dual_regime}
\end{figure}

Figure~\ref{fig:vita_dual_regime} (full numeric table in Appendix~\ref{app:mlx}, Table~\ref{tab:app_vita_full}) validates zero-code transfer across 180 VITA-Bench runs. On 20-tool \textsc{Delivery30}, placeholder blindness traps \textsc{PAAC-Proxy} in verbatim clock-parsing crashes (Appendix~\ref{app:cases}, Figure~\ref{fig:case_f3_vita_delivery}), whereas \ppco{} leads scored binary (44.8\%), scored rubric (84.6\%), and pooled rubric (84.8\%) with 0/668 disclosures and $-$42.6\% cloud calls. On 66-tool \textsc{Cross30}, \textsc{PAAC-Proxy} completion drops to 66.7\% (20/30; binary 6.7\%, 2/30), whereas \ppco{} sustains \textbf{96.7\%} completion (29/30; \textbf{+30.0\,pp}, $p=0.0117$; pooled $p=0.0034$) while leading binary success (\textbf{10.0\%}, 3/30 vs.\ 0.0\% \textsc{Local-Only}) and overall rubric (\textbf{56.2\%}), enforces zero-code payment gates and timestamp grounding (Figure~\ref{fig:case_f4_vita_cross30}), achieves \textbf{0/192,728} linkability and \textbf{0/795,272} cross-task reuse (0 high-sensitivity PII leaked), and cuts calls by \textbf{44.0\%}. Consumer Apple Silicon M5 Pro replication (MLX) reproduces the utility lift (85.4\% vs.\ 77.1\% overall; 85.0\% vs.\ 70.0\% \textsc{Test20}) with 0/2,066 disclosures and 0/11,976 linkability (Appendix~\ref{app:mlx}, Table~\ref{tab:app_mlx}).

%% file: sections/06_related_work.tex
\section{Related Work}
\label{sec:related_work}

\paragraph{Privacy-Preserving Inference and Agent Privacy.}
Foundations span $k$-anonymity \citep{sweeney2002kanonymity}, text anonymization \citep{lison2021anonymisation}, and contextual integrity \citep{nissenbaum2004ci}, with benchmarks exposing agent leakage \citep{mireshghallah2024confaide,shao2024privacylens,mireshghallah2024trustnobot,zhang2026privacyrisks} and inferential recovery \citep{staab2024beyond}. Defenses use differentially private rewriting \citep{utpala2023dp,tong2025inferdpt}, split-and-denoise \citep{mai2024split}, prompt sanitization \citep{chen2023has,lin2025emojiprompt,chong2025casper,chowdhury2026preempt}, or redacted planning and isolation such as PAPILLON \citep{siyan2025papillon}, PRISM \citep{zhan2026prism}, PAAC \citep{yuan2026paac}, PlanTwin \citep{yu2026plantwin}, and AirGapAgent \citep{bagdasarian2024airgapagent}. Whereas PlanTwin projects environments into abstract graphs for a remote planner, \ppco{} keeps execution local and projects single-step relational invariants strictly to critique concrete edge drafts, avoiding both semantic blindness and persistent linkability.

\paragraph{Routing, Critique, Guardrails, and Test-Time Compute.}
Model routers cut cost \citep{chen2024frugalgpt,ding2024hybridllm,aggarwal2024automix,ong2025routellm,yue2025masrouter,yuan2025mobihoc,yi2026ecoagent,fang2026bridging}, yet whole-episode routing leaks data and confidence gating fails under miscalibration \citep{kuhn2023semantic,xiong2024uncertainty,farquhar2024hallucinations,wen2025abstention}. Intrinsic self-refinement \citep{madaan2023selfrefine,shinn2023reflexion,zheng2023judge} falters without external verification \citep{huang2024selfcorrect,gou2024critic,lightman2024verify}, while safety suites \citep{ruan2024toolemu,yuan2024rjudge,zhan2024injecagent,liu2024promptinjection} and guardrails \citep{xiang2025guardagent,chen2025shieldagent,debenedetti2026camel} assume shared plaintext visibility. Finally, chain-of-thought scaling \citep{wei2022cot,snell2025testtime,muennighoff2025s1,deepseek2025r1} triggers overthinking \citep{chen2025overthinking,sui2025stopoverthinking}; \ppco{} extends asymmetric draft-and-verify efficiency \citep{leviathan2023speculative} across interactive tool benchmarks and agent systems \citep{qin2024toolllm,zhou2024webarena,mialon2024gaia,xie2024osworld,jimenez2024swebench,kim2024llmcompiler,shen2023hugginggpt,hong2024metagpt,wu2024autogen,kang2026acon}.

%% file: sections/07_conclusion.tex
\section{Conclusion}
\label{sec:conclusion}

We exposed the redaction--coherence deadlock of data-to-cloud planning alongside silent overconfidence and commitment-boundary localization in compact edge agents, introducing \ppco{}, a domain-agnostic control-to-local verification framework. Auditing only committal drafts over fresh randomized aliases, coarse temporal abstractions, a fail-closed barrier, conditional branch downlinks, and polluted-reasoning rollback eliminates direct literal disclosure and cross-call alias linkability with zero privacy tax. Across $\tau^2$-Bench, frontier inference audits, dual-domain \textsc{Fast-Edge} regimes, 66-tool VITA-Bench transfer, and consumer Apple Silicon hardware, inverting collaboration simultaneously delivers privacy, reliability, remote efficiency, and $>2\times$ faster edge execution.

\clearpage
\section*{Limitations}
\label{sec:limitations}

Our threat model follows the standard edge-cloud privacy assumption of a trusted local execution environment paired with an honest-but-curious cloud inference provider; defending against actively adversarial cloud providers that attempt to inject malicious instructions into downlink critiques or covert timing side channels represents a complementary security direction. Second, while our ephemeral privacy membrane eliminates direct literal disclosure and cross-call handle linkability and suppresses high-sensitivity PII inference under frontier reasoning adversaries, establishing formal information-theoretic or differential-privacy bounds over aggregate structural metadata (such as coarse temporal bucket distributions) remains an open theoretical avenue. Finally, \ppco{} targets policy-governed interactive tool workflows with explicit public rules and typed tool mutation semantics; extending commitment-boundary verification to open-ended creative settings without explicit specifications or to multimodal GUI environments with implicit visual side effects is a promising direction for future work.

\section*{Ethics Statement}
\label{sec:ethics}

All experiments were conducted exclusively on publicly available synthetic benchmarks ($\tau^2$-Bench and VITA-Bench) containing simulated user profiles and mock operational records; no real human personal data were collected, processed, or transmitted. Our privacy-preserving framework is designed to strengthen user data sovereignty and prevent unnecessary exposure of personal records to third-party inference providers.

%% file: sections/08_appendix.tex

\section{Formal Proofs, Full Splits, Cost Ledgers, and Fast-Edge Breakdown}
\label{app:full_stats}

\subsection{Proof Sketches for Propositions~\ref{prop:entropy_gap} and~\ref{prop:zero_link}}
\label{app:proofs}

\paragraph{Proof Sketch of Proposition~\ref{prop:entropy_gap}.}
Let $h_t = (X_{\mathrm{priv}}^{(\le t)}, X_{\mathrm{pub}}^{(\le t)})$ and let $\Phi$ remove private entity literals and raw timestamps. Any valid generative action $a_t^*$ requires exact bindings $\theta_t \subseteq X_{\mathrm{priv}}^{(\le t)}$ (e.g., selecting an upcoming vs.\ past reservation). By the chain rule of conditional entropy, $H(a_t^* \mid \Phi(h_t), \Pi) = H(a_t^* \mid h_t, \Pi) + I(a_t^*; X_{\mathrm{priv}}^{(\le t)} \mid \Phi(h_t), \Pi)$, which grows large whenever $\Phi$ removes distinguishing identities or chronological orderings. Conversely, auditing a concrete local draft $\hat{a}_t \sim \pi_{\mathrm{edge}}(h_t)$ reduces compliance $y_t = \mathbb{I}[\mathrm{Valid}(\hat{a}_t, h_t, \Pi)]$ to a function of public rules $\Pi$ and single-step relational invariants $R(h_t, \hat{a}_t)$ (intra-step handle equality, schema types, numeric balances, and coarse $\Phi_{\mathrm{time}}$). Whenever $\Phi_t$ is sufficient for $R(h_t, \hat{a}_t)$, the data processing inequality gives $H(y_t \mid \Phi_t(h_t, \hat{a}_t), \Pi) \approx H(y_t \mid h_t, \hat{a}_t, \Pi)$; whenever compliance additionally depends on a masked attribute $x$ (such as membership tier in Figure~\ref{fig:architecture}), the critic downlinks a compact conditional branch checklist $\{(c_k(x) \Rightarrow r_k)\}$ resolved deterministically over local plaintext $h_t$.

\paragraph{Proof Sketch of Proposition~\ref{prop:zero_link}.}
A stateful multi-turn planner $f_{\mathrm{cloud}}(\Phi(h_t))$ requires cross-turn co-reference $\psi_{t_1}(e) = \psi_{t_2}(e)$, making the observed handle co-occurrence graph $G_{\mathrm{obs}}$ isomorphic to a non-trivial subgraph of $G_{\mathrm{ent}}$, so $I(G_{\mathrm{ent}}; Z_{1:M}) > 0$. Under stateless verification, each call $m$ samples fresh 11-digit suffixes via \texttt{secrets.randbelow} over $[10^{10}, 10^{11}-1]$ with collision-free assignment (\texttt{used\_suffixes}), achieving zero observed cross-call and cross-task alias reuse (0/50,241 on $\tau^2$-Bench; 0/192,728 intra-task and 0/795,272 cross-task on VITA-Bench) while preserving every intra-request equality $\xi_m(e_i) = \xi_m(e_j) \iff e_i = e_j$. Note that handle disjointness eliminates static alias linkability; inferential privacy against semantic context correlation is audited empirically in Section~\ref{sec:attack}.

\subsection{Complete \texorpdfstring{$\tau^2$}{tau2}-Bench Splits, Cost Ledgers, and Fast-Edge Breakdown}

Tables~\ref{tab:app_full_splits} and~\ref{tab:app_cost_tokens} provide full Train/Test/Pooled Wilson 95\% CIs, exact two-sided McNemar matrices, and role-separated token/USD ledgers supporting Table~\ref{tab:main_three_domain}; Table~\ref{tab:app_fast_edge} provides the complete 9-row dual-domain Fast-Edge numeric ledger supporting Figure~\ref{fig:fast_edge_pareto} (\S\ref{sec:fast_edge}).

\begin{table}[htbp]
\centering
\resizebox{\textwidth}{!}{%
\begin{tabular}{llccccc}
\toprule
\textbf{Domain} & \textbf{Split} & \textbf{Local-Only ($\mathrm{N}_0$)} & \textbf{PAAC-Proxy (P2)} & \textbf{\ppco{} (Ours, P2\_STRICT)} & \textbf{Cloud-Only (P0)} & \textbf{\ppco{} vs.\ PAAC (McNemar)} \\
 & ($N$) & Pass (Wilson 95\% CI) & Pass (Wilson 95\% CI) & Pass (Wilson 95\% CI) & Pass (Wilson 95\% CI) & $[n_{11}, n_{10};\, n_{01}, n_{00}]$, exact $p$ \\
\midrule
\multirow{3}{*}{\textbf{Airline}}
 & Train (30) & 80.0\% [62.7, 90.5] & 70.0\% [52.1, 83.3] & \textbf{93.3\%} [78.7, 98.2] & 86.7\% [70.3, 94.7] & $[21, +7;\, -0, 2]$, $p=0.0156$ \cmark \\
 & Test (20)  & 85.0\% [64.0, 94.8] & 45.0\% [25.8, 65.8] & 80.0\% [58.4, 91.9] & \textbf{85.0\%} [64.0, 94.8] & $[8, +8;\, -1, 3]$, $p=0.0391$ \cmark \\
 & \cellcolor{ppcoRow}\textbf{ALL (50)} & \cellcolor{ppcoRow}82.0\% [69.2, 90.2] & \cellcolor{ppcoRow}60.0\% [46.2, 72.4] & \cellcolor{ppcoRow}\textbf{88.0\%} [76.2, 94.4] & \cellcolor{ppcoRow}86.0\% [73.8, 93.0] & \cellcolor{ppcoRow}$[29, +15;\, -1, 5]$, $p=5.19\times 10^{-4}$ \cmark \\
\midrule
\multirow{3}{*}{\textbf{Retail}}
 & Train (74) & 89.2\% [80.1, 94.4] & 78.4\% [67.7, 86.2] & 82.4\% [72.2, 89.4] & \textbf{90.5\%} [81.7, 95.3] & $[51, +10;\, -7, 6]$, $p=0.629$ \textcolor{sigGray}{--} \\
 & Test (40)  & 82.5\% [68.1, 91.3] & 80.0\% [65.2, 89.5] & \textbf{87.5\%} [73.9, 94.5] & \textbf{87.5\%} [73.9, 94.5] & $[28, +7;\, -4, 1]$, $p=0.549$ \textcolor{sigGray}{--} \\
 & \cellcolor{ppcoRow}\textbf{ALL (114)} & \cellcolor{ppcoRow}86.8\% [79.4, 91.9] & \cellcolor{ppcoRow}78.9\% [70.6, 85.4] & \cellcolor{ppcoRow}84.2\% [76.4, 89.8] & \cellcolor{ppcoRow}\textbf{89.5\%} [82.5, 93.9] & \cellcolor{ppcoRow}$[79, +17;\, -11, 7]$, $p=0.345$ \textcolor{sigGray}{--} \\
\midrule
\multirow{3}{*}{\textbf{Telecom}}
 & Train (74) & \textbf{100.0\%} [95.1, 100] & 89.2\% [80.1, 94.4] & 98.6\%$^\dagger$ [92.6, 99.8] & 95.9\% [88.7, 98.6] & $[65, +7;\, -1, 0]$, $p=0.070$ \textcolor{sigGray}{--} \\
 & Test (40)  & 95.0\% [83.5, 98.6] & 95.0\% [83.5, 98.6] & \textbf{100.0\%} [91.2, 100] & 87.5\% [73.9, 94.5] & $[38, +2;\, -0, 0]$, $p=0.500$ \textcolor{sigGray}{--} \\
 & \cellcolor{ppcoRow}\textbf{ALL (114)} & \cellcolor{ppcoRow}98.2\% [93.8, 99.5] & \cellcolor{ppcoRow}91.2\% [84.6, 95.2] & \cellcolor{ppcoRow}\textbf{99.1\%}$^\dagger$ [95.2, 99.8] & \cellcolor{ppcoRow}93.0\% [86.8, 96.4] & \cellcolor{ppcoRow}$[103, +9;\, -1, 0]$, $p=0.0215$ \cmark \\
\midrule
\multirow{3}{*}{\textbf{Pooled}}
 & Train (178) & \textbf{92.1\%} [87.2, 95.3] & 81.5\% [75.1, 86.5] & 91.0\%$^\dagger$ [85.8, 94.4] & \textbf{92.1\%} [87.2, 95.3] & $[137, +24;\, -8, 8]$, $p=0.0070$ \cmark \\
 & Test (100)  & 88.0\% [80.2, 93.0] & 79.0\% [70.0, 85.8] & \textbf{91.0\%} [83.8, 95.2] & 87.0\% [79.0, 92.2] & $[74, +17;\, -5, 4]$, $p=0.0169$ \cmark \\
 & \cellcolor{ppcoRow}\textbf{ALL (278)} & \cellcolor{ppcoRow}90.6\% [86.6, 93.5] & \cellcolor{ppcoRow}80.6\% [75.5, 84.8] & \cellcolor{ppcoRow}\textbf{91.0\%}$^\dagger$ [87.0, 93.8] & \cellcolor{ppcoRow}90.3\% [86.2, 93.2] & \cellcolor{ppcoRow}$[211, +41;\, -13, 12]$, $p=1.75\times 10^{-4}$ \cmark \\
\bottomrule
\end{tabular}}
\caption{Complete Train, Test, and Pooled breakdown of Table~\ref{tab:main_three_domain} with Wilson 95\% CIs and exact two-sided McNemar tests (\cmark: $p<0.05$). Fast-Edge + \ppco{} lifts Retail ALL to \textbf{89.5\%} ($+18/{-}6$, $p=0.0227$ \cmark; Table~\ref{tab:app_fast_edge}). $^\dagger$Excludes 1 unscored Telecom train task ($n=277$ paired).}
\label{tab:app_full_splits}
\end{table}

\begin{table}[htbp]
\centering
\resizebox{\textwidth}{!}{%
\begin{tabular}{llrrrrrrr}
\toprule
\textbf{Domain} & \textbf{Arm} & \textbf{Local Out Tok} & \textbf{Cloud In Tok} & \textbf{Cloud Out Tok} & \textbf{Critic/Agent \$} & \textbf{User Sim.\ \$} & \textbf{Total Settled \$} & \textbf{Calls} \\
\midrule
\multirow{4}{*}{\textbf{Airline (50)}}
 & Local-Only ($\mathrm{N}_0$) & 499,482 & 0 & 0 & \$0.00 & \$0.59 & \$0.59 & 0 \\
 & PAAC-Proxy (P2) & 0 & 3,719,998 & 274,528 & \$1.45 & \$0.68 & \$2.13 & 540 \\
 & \cellcolor{ppcoRow}\textbf{\ppco{} (P2\_STRICT)} & \cellcolor{ppcoRow}742,689 & \cellcolor{ppcoRow}2,346,320 & \cellcolor{ppcoRow}691,690 & \cellcolor{ppcoRow}\$1.53 & \cellcolor{ppcoRow}\$0.54 & \cellcolor{ppcoRow}\$2.08 & \cellcolor{ppcoRow}\textbf{264} \\
 & Cloud-Only (P0) & 0 & 3,535,842 & 182,600 & \$1.28 & \$0.55 & \$1.83 & 504 \\
\midrule
\multirow{4}{*}{\textbf{Retail (114)}}
 & Local-Only ($\mathrm{N}_0$) & 640,142 & 0 & 0 & \$0.00 & \$1.44 & \$1.44 & 0 \\
 & PAAC-Proxy (P2) & 0 & 9,996,868 & 483,739 & \$3.58 & \$1.15 & \$4.97 & 1,416 \\
 & \cellcolor{ppcoRow}\textbf{\ppco{} (P2\_STRICT)} & \cellcolor{ppcoRow}767,253 & \cellcolor{ppcoRow}5,204,705 & \cellcolor{ppcoRow}1,071,073 & \cellcolor{ppcoRow}\$2.87 & \cellcolor{ppcoRow}\$1.06 & \cellcolor{ppcoRow}\$4.22 & \cellcolor{ppcoRow}\textbf{645} \\
 & Cloud-Only (P0) & 0 & 9,563,382 & 380,578 & \$3.41 & \$1.01 & \$4.67 & 1,374 \\
\midrule
\multirow{4}{*}{\textbf{Telecom (114)}}
 & Local-Only ($\mathrm{N}_0$) & 551,548 & 0 & 0 & \$0.00 & \$2.36 & \$2.36 & 0 \\
 & PAAC-Proxy (P2) & 0 & 16,403,516 & 620,641 & \$5.70 & \$2.09 & \$7.79 & 1,807 \\
 & \cellcolor{ppcoRow}\textbf{\ppco{} (P2\_STRICT)} & \cellcolor{ppcoRow}598,355 & \cellcolor{ppcoRow}8,190,252 & \cellcolor{ppcoRow}1,172,752 & \cellcolor{ppcoRow}\$3.86 & \cellcolor{ppcoRow}\$2.20 & \cellcolor{ppcoRow}\$6.07 & \cellcolor{ppcoRow}\textbf{836} \\
 & Cloud-Only (P0) & 0 & 16,502,480 & 542,710 & \$5.68 & \$1.95 & \$7.62 & 1,797 \\
\midrule
\multirow{4}{*}{\textbf{Pooled (278)}}
 & Local-Only ($\mathrm{N}_0$) & 1,691,172 & 0 & 0 & \$0.00 & \$4.39 & \$4.39 & 0 \\
 & PAAC-Proxy (P2) & 0 & 30,120,382 & 1,378,908 & \$10.73 & \$3.92 & \$14.89 & 3,763 \\
 & \cellcolor{ppcoRow}\textbf{\ppco{} (P2\_STRICT)} & \cellcolor{ppcoRow}2,108,297 & \cellcolor{ppcoRow}\textbf{15,741,277} & \cellcolor{ppcoRow}2,935,515 & \cellcolor{ppcoRow}\textbf{\$8.27} & \cellcolor{ppcoRow}\$3.80 & \cellcolor{ppcoRow}\textbf{\$12.36} & \cellcolor{ppcoRow}\textbf{1,745} \\
 & Cloud-Only (P0) & 0 & 29,601,704 & 1,105,888 & \$10.37 & \$3.51 & \$14.12 & 3,675 \\
\bottomrule
\end{tabular}}
\caption{Role-separated token usage and settled provider USD costs across all 278 $\tau^2$-Bench tasks. \ppco{} cuts cloud input tokens by 47.7\%, cloud calls by 53.6\%, and agent/critic cloud spend by 22.9\% vs.\ PAAC-Proxy.}
\label{tab:app_cost_tokens}
\end{table}

\begin{table}[htbp]
\centering
\resizebox{\textwidth}{!}{%
\begin{tabular}{llcccccccc}
\toprule
\textbf{Domain} & \textbf{Regime} & \textbf{ALL} $\uparrow$ & \textbf{Test} $\uparrow$ & \textbf{Direct Discl.} $\downarrow$ & \textbf{Link.} $\downarrow$ & \textbf{Edge Wall} $\downarrow$ & \textbf{Edge Tok} $\downarrow$ & \textbf{Calls} $\downarrow$ & \textbf{Critic \$} \\
\midrule
\multirow{4}{*}{\textbf{Airline (50)}}
 & Fast-Edge $\mathrm{N}_0$ (No-Think) & 70.0\% & 65.0\% & -- & -- & 57.3s & 3,866 & 0.00 & \$0.00 \\
 & \cellcolor{ppcoRow}\textbf{Fast-Edge + \ppco{} (Ours)} & \cellcolor{ppcoRow}\textbf{88.0\%}$^*$ & \cellcolor{ppcoRow}\textbf{90.0\%} & \cellcolor{ppcoRow}\textbf{0/1,735 (0.0\%)} & \cellcolor{ppcoRow}\textbf{0.0\%} & \cellcolor{ppcoRow}\textbf{76.4s} & \cellcolor{ppcoRow}\textbf{5,235} & \cellcolor{ppcoRow}5.62 & \cellcolor{ppcoRow}\textbf{\$1.43} \\
 & Thinking $\mathrm{N}_0$ (Local-Only) & 82.0\% & 85.0\% & -- & -- & 136.5s & 9,990 & 0.00 & \$0.00 \\
 & Thinking + \ppco{} (Ours) & \textbf{88.0\%} & 80.0\% & 0/2,047 (0.0\%) & 0.0\% & 200.1s & 14,854 & 5.28 & \$1.53 \\
\midrule
\multirow{5}{*}{\textbf{Retail (114)}}
 & Fast-Edge $\mathrm{N}_0$ (No-Think) & 87.6\%$^\dagger$ & 89.7\% & -- & -- & 37.9s & 2,339 & 0.00 & \$0.00 \\
 & \cellcolor{ppcoRow}\textbf{Fast-Edge + \ppco{} (Ours)} & \cellcolor{ppcoRow}\textbf{89.5\%}$^\ddagger$ & \cellcolor{ppcoRow}\textbf{87.5\%} & \cellcolor{ppcoRow}\textbf{0/2,236 (0.0\%)} & \cellcolor{ppcoRow}\textbf{0.0\%} & \cellcolor{ppcoRow}\textbf{44.2s} & \cellcolor{ppcoRow}\textbf{2,810} & \cellcolor{ppcoRow}6.30 & \cellcolor{ppcoRow}\textbf{\$2.53} \\
 & Thinking $\mathrm{N}_0$ (Local-Only) & 86.8\% & 82.5\% & -- & -- & 105.7s (e2e) & -- & 0.00 & \$0.00 \\
 & Thinking + \ppco{} (Ours) & 84.2\% & \textbf{87.5\%} & 0/2,216 (0.0\%) & 0.0\% & 94.1s & 6,730 & 5.66 & \$2.87 \\
 & Cloud-Only (P0, \textit{raw}) & \textbf{89.5\%} & \textbf{87.5\%} & 100.0\% & -- & 0.0s & 0 & 12.05 & \$3.41 \\
\bottomrule
\end{tabular}}
\caption{Complete dual-domain Fast-Edge numeric breakdown supporting Figure~\ref{fig:fast_edge_pareto} ($N=164$, pooled \textbf{89.0\%}). $^*$Airline: +18.0\,pp over Fast-Edge $\mathrm{N}_0$ ($+11/{-}2$, $p=0.0225$, 11/11 rescued via \textsc{Revise}), \textbf{2.62$\times$} faster ($-$64.8\% tok, \$0.029/task). $^\ddagger$Retail: \textbf{89.5\%} matching raw Cloud-Only (+10.5\,pp vs.\ PAAC, $p=0.0227$), \textbf{2.13$\times$} faster ($-$58.2\% tok, \$0.022/task). $^\dagger$1 TLS-unscored task (86.8\% full-114).}
\label{tab:app_fast_edge}
\end{table}

\subsection{Passive Inference Attack Protocol and Attribution}
\label{app:attack_breakdown}

\paragraph{Independent Reference Extraction and Link Scoring Protocol.}
To prevent circular auditing against the masking code, the nine-category ground-truth fact set (\texttt{protected\_fact\_reference}) is extracted offline directly from raw \texttt{USER\_MESSAGE} and \texttt{TOOL\_RESULTS} entries in \texttt{local\_agent\_trace.jsonl}, strictly independent of alias registration. For each of the 20 paired Airline tasks (seed~42 uniform sample), \texttt{DeepSeek-V4-Pro} receives a clean prior-only prompt (policy only, 0 exchanges) and the complete confirmed outbound transcript, submitting at most 3 guesses per $(\text{kind}, \text{category})$ across \texttt{EXACT}, \texttt{ATTRIBUTE}, and \texttt{LINK}. In \texttt{PAAC-Proxy}, the episode-persistent registry records \textbf{394} eligible same-object alias pairs (\texttt{snapshot["links"]}), of which the adversary compromises \textbf{40/394 (10.2\%)} from 132 \texttt{LINK} guesses. In \ppco{} \texttt{P2\_STRICT}, stateless per-call rotation yields 0/12,846 repeated handles and \textbf{0} registered persistent cross-call alias pairs (all 111 attacker \texttt{LINK} guesses score 0 hits against the persistent pair matcher; purely semantic co-reference across unlinked handles is not scored by this static pair metric and remains bounded by our threat-model scope in Limitations).

\paragraph{Attribute Hit Attribution.}
Auditing all 46 attribute guess hits (43 unique targets) under \ppco{} \texttt{P2\_STRICT} in Table~\ref{tab:inference_attack} confirms 100\% provenance from public benchmark metadata: (1)~37 hits (30 year, 7 month) from combining the public reference clock (\texttt{2024-05-15}) with coarse \texttt{temporal\_relations}, and (2)~9 hits from public 3-letter payment-type prefixes (\texttt{cre/gif/cer}). Zero high-sensitivity PII attributes (name initials, email domains, payment digits, order IDs, user handles) were recovered across all arms.

\section{Trigger Schedule Sensitivity: Commitment-Boundary vs.\ Periodic-K3}
\label{app:periodic}

\paragraph{Motivation.}
Having established control-to-local verification in the main text, two natural mechanistic questions follow: (i) Do \ppco{}'s gains hinge on trigger tuning, or do they arise from paradigm inversion and the ephemeral membrane itself? (ii) What pre-write safety and diagnostic efficiency gains does semantic commitment gating achieve over schedule-blind \texttt{Periodic-K3} (auditing every 3 local steps via \texttt{(local\_step + 1) \% 3 == 0})?

\begin{table}[H]
\centering
\resizebox{\textwidth}{!}{%
\begin{tabular}{lcccl}
\toprule
\textbf{Diagnostic Metric (Airline Base50, $N=50$)} & \textbf{Commitment-Boundary (\ppco{})} & \textbf{Periodic-K3} & \textbf{Ratio / $\Delta$} & \textbf{Mechanistic Implication} \\
\midrule
Official Task Pass Rate (ALL / Test20) $\uparrow$ & \textbf{88.0\%} / 80.0\% & \textbf{88.0\%} / 80.0\% & Tied & Paradigm robust even under blind schedules \\
Privacy (9-Cat Discl.\ / Link.\ / Frags) $\downarrow$ & \textbf{0.0\% / 0.0\% / 0} & \textbf{0.0\% / 0.0\% / 0} & Equal & Shared stateless ephemeral privacy membrane \\
\midrule
\rowcolor{ppcoRow}\textbf{Pre-Write Gate Coverage (DB Writes)} $\uparrow$ & \textbf{95.5\% (42/44)}$^*$ & 33.3\% (15/45) & \textbf{2.86$\times$} & Periodic leaves \textbf{66.7\% (30/45)} writes unaudited \\
\rowcolor{ppcoRow}\textbf{Pre-Commit Tool Coverage (Write+Esc.)} $\uparrow$ & \textbf{97.1\% (67/69)}$^*$ & 34.3\% (24/70) & \textbf{2.83$\times$} & Periodic skips \textbf{65.7\% (46/70)} irreversible calls \\
\midrule
Pure Read-Only Audits Triggered (Waste) $\downarrow$ & \textbf{0 / 291 (0.0\%)} & 118 / 204 (57.8\%) & \textbf{0\% waste} & Nearly 60\% of Periodic calls hit 0\%-error reads \\
Pure Read-Only Audits Delivered (Waste) $\downarrow$ & \textbf{0 / 254 (0.0\%)} & 117 / 197 (59.4\%) & -- & Only 2/117 (1.7\%) read audits changed action \\
\midrule
Defect Catch Rate (\textsc{Revise} / Delivered) $\uparrow$ & \textbf{48.4\% (123/254)}$^\dagger$ & 26.4\% (52/197) & \textbf{1.83$\times$} & Nearly double diagnostic density per call \\
Action-Change Yield (Changed / Delivered) $\uparrow$ & \textbf{47.6\% (121/254)} & 20.3\% (40/197) & \textbf{2.35$\times$} & Over double actionable fixes per cloud call \\
Revision Conversion (Changed / \textsc{Revise}) $\uparrow$ & \textbf{98.4\% (121/123)} & 76.9\% (40/52) & \textbf{+21.5\,pp} & Boundary-timed advice converts nearly 100\% \\
\midrule
Mean Cloud Calls / Task (Critic Spend) & 5.28 (\$1.53) & \textbf{3.96} (\$0.91) & +1.32 calls & Cost of deterministic pre-write safety invariant \\
\bottomrule
\end{tabular}}
\caption{Event-sequence-aligned comparison of \textbf{Commitment-Boundary} vs.\ \textbf{Periodic-K3} on Airline Base50 ($N=50$, 699 vs.\ 658 actions). $^*$Within the 8-call cap, Commitment-Boundary covers \textbf{100.0\%} of DB writes (42/42) and write+escalation tools (67/67); the only 2 un-gated writes (Tasks~23, 33) followed \texttt{episode\_critic\_budget\_reached}. $^\dagger$51 raw attempts: 48.8\% (126/258).}
\label{tab:app_periodic_audit}
\end{table}

\begin{figure}[H]
\centering
\includegraphics[width=0.84\textwidth]{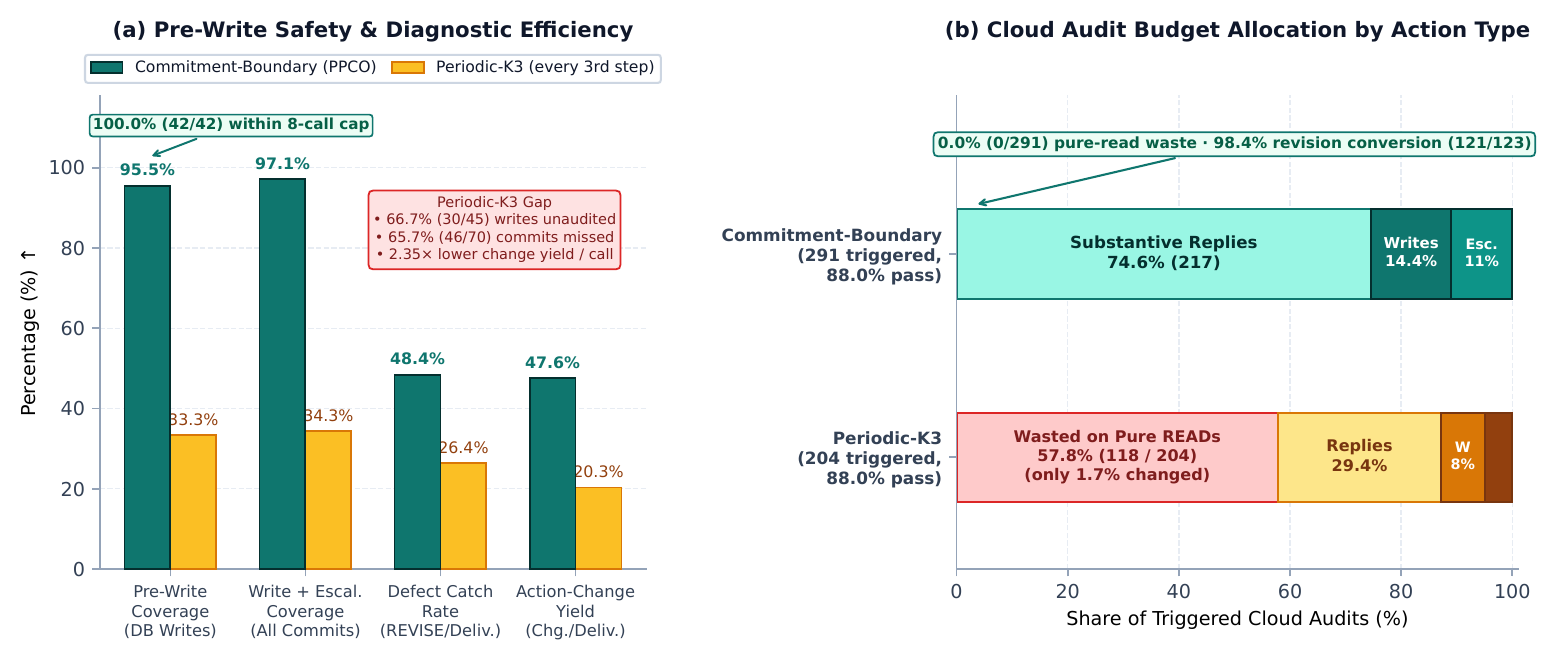}
\caption{Pre-write safety audit on Airline Base50 (Table~\ref{tab:app_periodic_audit}). (a) Commitment-Boundary covers 95.5\% of DB writes (100\% in-cap) with 2.35$\times$ action-change yield; Periodic-K3 leaves 66.7\% of writes unaudited. (b) Periodic-K3 wastes 57.8\% of triggers on zero-error reads vs.\ 0.0\% for Commitment-Boundary.}
\label{fig:app_periodic_audit}
\end{figure}

\paragraph{Two Reinforcing Conclusions.}
Event-sequence-aligned auditing across all 50 trajectories (Table~\ref{tab:app_periodic_audit}, Figure~\ref{fig:app_periodic_audit}) yields two findings reinforcing our main claims:
(1)~\textbf{Paradigm Robustness:} Even under naive periodic sampling, control-to-local + \texttt{P2\_STRICT} achieves 88.0\% (+28.0\,pp over PAAC-Proxy) with 0/2,128 disclosures and 0/9,153 linkability, proving that core gains stem from paradigm inversion rather than brittle trigger tuning while exposing a \$0.91 low-budget point.
(2)~\textbf{Pre-Write Safety and Signal Density:} Periodic-K3 wastes \textbf{57.8\%} of triggers (118/204) on zero-error read queries (only 2/117 changed action) while leaving \textbf{66.7\% (30/45)} of DB writes unaudited. Semantic commitment gating enforces \textbf{100.0\% within-budget pre-write coverage (42/42)}, \textbf{2.35$\times$ action-change yield} (47.6\% vs.\ 20.3\%), and \textbf{98.4\% revision conversion} (121/123), directly corroborating Section~\ref{sec:motivation_diagnosis}.

\section{Full VITA-Bench Breakdown and Consumer Apple MLX Replication}
\label{app:mlx}

Table~\ref{tab:app_vita_full} reports the complete 6-row numeric breakdown of VITA-Bench English (60 tasks / 180 runs) supporting Figure~\ref{fig:vita_dual_regime} (\S\ref{sec:vita}), and Table~\ref{tab:app_mlx} reports our independent consumer hardware replication on a MacBook Pro (Apple Silicon M5 Pro) running \texttt{Qwen3.5-9B} BF16 natively via Apple MLX (\texttt{mlx=0.32.5}, \texttt{mlx-lm=0.32.0}).

\begin{table}[htbp]
\centering
\resizebox{\textwidth}{!}{%
\begin{tabular}{llccccccc}
\toprule
\textbf{Regime} & \textbf{Method} & \textbf{Compl.} $\uparrow$ & \textbf{Binary (All / Sc.)} $\uparrow$ & \textbf{Rubric (All / Sc.)} $\uparrow$ & \textbf{Pooled} $\uparrow$ & \textbf{Direct Discl.} $\downarrow$ & \textbf{Linkability} $\downarrow$ & \textbf{Cloud Calls} $\downarrow$ \\
\midrule
\multirow{3}{*}{\textbf{Delivery30} \textit{(20 tools)}}
 & Local-Only ($\mathrm{N}_0$) & \textbf{30/30 (100\%)} & 43.3\% / 43.3\% & 80.7\% / 80.7\% & 82.5\% & -- & -- & 0 \\
 & PAAC-Proxy (P2) & 27/30 (90.0\%) & 36.7\% / 40.7\% & 72.2\% / 80.2\% & 78.9\% & 0/650 (0.00\%) & 98.7\% & 676 \\
 & \cellcolor{ppcoRow}\textbf{\ppco{} (0-code)} & \cellcolor{ppcoRow}29/30 (96.7\%) & \cellcolor{ppcoRow}\textbf{43.3\% / 44.8\%} & \cellcolor{ppcoRow}\textbf{81.8\% / 84.6\%} & \cellcolor{ppcoRow}\textbf{84.8\%} & \cellcolor{ppcoRow}\textbf{0/668 (0.00\%)} & \cellcolor{ppcoRow}\textbf{0.00\%} & \cellcolor{ppcoRow}\textbf{388 ($-$42.6\%)} \\
\midrule
\multirow{3}{*}{\textbf{Cross30} \textit{(66 tools)}}
 & Local-Only ($\mathrm{N}_0$) & 25/30 (83.3\%) & 0.0\% / 0.0\% & 51.5\% / 61.8\% & 68.4\% & -- & -- & 0 \\
 & PAAC-Proxy (P2) & 20/30 (66.7\%) & 6.7\% / 10.0\% & 43.9\% / 65.9\% & 68.0\% & 0/1,807 (0.00\%) & 99.9\% & 1,125 \\
 & \cellcolor{ppcoRow}\textbf{\ppco{} (0-code)} & \cellcolor{ppcoRow}\textbf{29/30 (96.7\%)}$^*$ & \cellcolor{ppcoRow}\textbf{10.0\% / 10.3\%} & \cellcolor{ppcoRow}\textbf{56.2\%} / 58.1\% & \cellcolor{ppcoRow}\textbf{69.3\%} & \cellcolor{ppcoRow}\textbf{0 High-Sens PII}$^\dagger$ & \cellcolor{ppcoRow}\textbf{0.00\%} & \cellcolor{ppcoRow}\textbf{620 ($-$44.9\%)} \\
\bottomrule
\end{tabular}}
\caption{Complete VITA-Bench English numeric results (60 tasks, 180 runs; 0 VITA-specific lines) supporting Figure~\ref{fig:vita_dual_regime}. $^*$Cross30 completion +30.0\,pp vs.\ PAAC ($p=0.0117$); pooled 58/60 (96.7\%) vs.\ 47/60 (78.3\%, $p=0.0034$), 0/192,728 linkability, 0/795,272 cross-task reuse, $-$44.0\% calls. $^\dagger$1 flagged overlapping-span artifact (\texttt{5 [NAME\_*] [NAME\_*] PM}); 0 high-sens.\ PII.}
\label{tab:app_vita_full}
\end{table}

\begin{table}[htbp]
\centering
\footnotesize
\setlength{\tabcolsep}{6pt}
\begin{tabular}{lcc}
\toprule
\textbf{Metric (Airline, M5 Pro MLX BF16)} & \textbf{Local-Only ($\mathrm{N}_0$)} & \textbf{\ppco{} (P2\_STRICT)} \\
\midrule
Matched Scored Pass Rate ($n=48$) $\uparrow$ & 37/48 (77.1\%) & \textbf{41/48 (85.4\%)} (+8.3\,pp) \\
Held-Out Test20 Pass Rate ($n=20$) $\uparrow$ & 14/20 (70.0\%) & \textbf{17/20 (85.0\%)} (+15.0\,pp) \\
Direct Disclosure (9-Cat Exact) $\downarrow$ & -- & \textbf{0 / 2,066 (0.00\%)} \\
Same-Task Handle Linkability $\downarrow$ & -- & \textbf{0 / 11,976 (0.00\%)} \\
Unresolved Date Fragments $\downarrow$ & -- & \textbf{0} \\
Mean Cloud Critic Calls / Task & 0.00 & 4.76 \\
\bottomrule
\end{tabular}
\caption{Consumer Apple Silicon M5 Pro replication (MLX BF16).}
\label{tab:app_mlx}
\end{table}

\section{Full Experimental Setup and Privacy Taxonomy}
\label{app:setup}

Tables~\ref{tab:app_setup} and~\ref{tab:app_privacy_taxonomy} report exact model revisions, serving engines, decoding parameters, seeds, budget caps, and the 9-category privacy taxonomy.

\begin{table}[htbp]
\centering
\scriptsize
\setlength{\tabcolsep}{4pt}
\begin{tabular}{p{2.2cm}p{2.2cm}p{10.4cm}}
\toprule
\textbf{Component} & \textbf{Setting} & \textbf{Exact Verified Configuration} \\
\midrule
\multirow{5}{*}{\textbf{Local Edge Agent}}
 & Model & \texttt{Qwen/Qwen3.5-9B} (BF16, rev.\ \texttt{c202236235762e1c871ad0ccb60c8ee5ba337b9a}) \\
 & Serving Engines & Server: vLLM \texttt{0.24.1.dev0+gee0da84ab.d20261114} (A100); Laptop: \texttt{mlx=0.32.5} / \texttt{mlx-lm=0.32.0} \\
 & Context / Output & $\tau^2$: 262,144 ctx / 32,768 max out; VITA: 131,072 ctx / dynamic $\min(16384,\,131072-\text{prompt}-32)$ \\
 & Decoding & \texttt{temperature=1.0}, \texttt{top\_p=0.95}, \texttt{top\_k=20}, \texttt{min\_p=0.0}, \texttt{presence\_penalty=1.5}, native RoPE (\texttt{yarn=false}) \\
 & Thinking Mode & Standard: \texttt{enable\_thinking=true}; Fast-Edge (\S\ref{sec:fast_edge}): \texttt{enable\_thinking=false} \\
\midrule
\multirow{3}{*}{\textbf{Cloud Critic / Proxy}}
 & Model & \texttt{deepseek-flash} (\texttt{thinking=enabled}, \texttt{reasoning\_effort=low}, \texttt{top\_p=0.95}, \texttt{max\_tokens=8192}) \\
 & Format & \texttt{stream=false}, \texttt{response\_format=\{"type":"json\_object"\}} (5-field schema; Figure~\ref{fig:appendix_critic_prompt}) \\
 & Budget Caps & $\tau^2$: max 8 critic calls/task (1,560-char feedback cap); VITA: max 40 calls/task (3,072-char cap) \\
\midrule
\multirow{3}{*}{\textbf{Simulators \& Judges}}
 & User Simulator & \texttt{deepseek-v4-pro} (\texttt{thinking=enabled}, \texttt{reasoning\_effort=max}; $\tau^2$: 16,384 tok; VITA: 8,192 tok) \\
 & Evaluators & $\tau^2$: official DB + communicate checks (+ on-demand NL judge); VITA: trajectory judge (\texttt{window=10}, \texttt{overlap=2}, 32,768 tok) \\
 & Seeds & \texttt{trial\_seed=300}; vLLM per-step seed \texttt{(42 + gen\_idx) \% (2\^{}31-1)}; MLX episode seed 42 \\
\bottomrule
\end{tabular}
\caption{Complete experimental configuration, model revisions, serving engines, decoding parameters, and budget caps.}
\label{tab:app_setup}
\end{table}

\subsection{Nine-Category Privacy Taxonomy and Implementation Details}
\label{app:taxonomy}

Table~\ref{tab:app_privacy_taxonomy} maps the four conceptual privacy membrane levels evaluated in Section~\ref{sec:ablations} (\textsc{Raw}, \textsc{PII-Only}, \textsc{Opaque}, \textsc{Ephemeral}) to their exact implementation identifiers, protected nine-category entity taxonomy, and deterministic egress invariants. In operational gating (\S\ref{sec:gate}), brief non-assertive clarifying questions $\mathcal{A}_{\mathrm{clarify}}$ are identified deterministically as utterances of at most 140 characters ending in ``?'' with no numeric, policy, or completion claims. In fail-closed egress verification (\S\ref{sec:membrane}), Pass~1 repairs residual split tokens or partial name spans on the serialized JSON payload, and Pass~2 independently certifies zero raw sensitive literals, unregistered handles, or unresolved date fragments before release. Across all 278 $\tau^2$-Bench tasks, \textbf{0} invalid regenerations ever fell back to the unrevised draft (\texttt{regen\_fallback=0}). On Airline Base50, 291 triggered boundary reviews yielded 254 delivered valid verdicts (131 \textsc{Approve}, 123 \textsc{Revise}), 31 fail-closed egress blocks (20 substantive replies and 11 write/commit candidates, all triggered by \texttt{unresolved\_calendar\_fragment}), and 6 malformed JSON verdicts (4 replies, 2 write/commit); fail-closed blocks preserve zero disclosure by executing locally rather than transmitting uncertified bytes (high-assurance deployments may optionally substitute explicit user confirmation or abort on blocked writes).

\begin{table}[H]
\centering
\scriptsize
\setlength{\tabcolsep}{4pt}
\begin{tabular}{p{2.7cm}p{5.1cm}p{7.0cm}}
\toprule
\textbf{Level (Code ID)} & \textbf{Protected Categories \& Handle Policy} & \textbf{Egress Invariants \& Auxiliary Signals} \\
\midrule
\textbf{\textsc{Raw}} (\texttt{P0\_UNREDACTED}) & None (raw plaintext sent to cloud critic) & No masking; isolates architectural effect without redaction. \\
\textbf{\textsc{PII-Only}} (\texttt{P1\_PII}, 6-cat) & \texttt{names}, \texttt{emails}, \texttt{phones}, \texttt{addresses}, \texttt{identity\_docs}, \texttt{payment\_info} & Fresh per-call handles; order IDs, user internals, and dates remain exposed (30.3\% 9-cat discl.). \\
\textbf{\textsc{Opaque}} (\texttt{P2\_OPAQUE}) & All 9 categories (+ \texttt{order\_ids}, \texttt{user\_internal}, \texttt{dates}) & Persistent opaque handles without coarse temporal buckets $\rightarrow$ 90.0\% link., 111 date fragments. \\
\rowcolor{ppcoRow}\textbf{\textsc{Ephemeral}} (\texttt{P2\_STRICT}) & All 9 categories with \textbf{ephemeral 11-digit random handles} per call & \textbf{Coarse \texttt{temporal\_relations}} (\texttt{order\_rank}, \texttt{same\_day\_group}, \texttt{vs\_now}, \texttt{age\_bucket}) + \textbf{two-pass fail-closed egress barrier} (0.00\% leak, 0.00\% link, 0 fragments). \\
\bottomrule
\end{tabular}
\caption{Privacy membrane levels (\textsc{Raw}--\textsc{Ephemeral} and exact code identifiers), protected 9-category taxonomy, and deterministic egress invariants.}
\label{tab:app_privacy_taxonomy}
\end{table}

\subsection{PAAC-Proxy Specification and Divergence from Published PAAC}
\label{app:paac_proxy}

\paragraph{Why Published PAAC Cannot Run Unmodified on Official $\tau^2$-Bench.}
Inspecting the official PAAC repository (\texttt{github.com/liangqiyuan/PAAC}, \texttt{src/data\_loader.py} and \texttt{src/tools.py}) reveals three structural modifications to $\tau^2$-Bench that are not detailed in \citet{yuan2026paac}:
(1)~\emph{Single-Turn Flattening:} \texttt{\_load\_tau2\_bench} eliminates the interactive user simulator entirely and injects the full ground-truth \texttt{tau2\_task.user\_scenario} verbatim into one static single-turn prompt;
(2)~\emph{Policy Clause Stripping:} \texttt{\_adapt\_policy\_for\_single\_turn} removes nine interactive policy clauses---including mandatory explicit user confirmation before state mutations, single-tool-per-turn limits, and no-simultaneous-reply rules---alongside three schema sections (\texttt{\#\#\# User}, \texttt{\#\#\# Product}, \texttt{\#\#\# Order}); and
(3)~\emph{Toolbox Merging and Partial Scoring:} \texttt{Tau2ToolBox} merges dual-control user tools directly into the assistant's toolset and \texttt{evaluate\_tau2\_task} scores only database/assertion hashes (omitting official \texttt{communicate\_info} and NL-assertion checks) over the \texttt{tau2-bench-verified} fork.

\paragraph{Unmodified Official Evaluation and Exact \textsc{PAAC-Proxy} Construction.}
In contrast, our evaluation preserves the \textbf{100\% unmodified official multi-turn half-duplex $\tau^2$-Bench and VITA-Bench protocols}, active user simulator, confirmation rules, and full official evaluators. To isolate the \emph{data-to-cloud redacted planning} paradigm cleanly on these unmodified protocols under identical cloud models (\texttt{DeepSeek-Flash}) and nine-category masking, \textsc{PAAC-Proxy} (\texttt{CloudActionAgent}, \texttt{P2\_OPAQUE}) \textbf{retains} PAAC's cloud-side action synthesis over persistent typed proxy tokens (\texttt{[NAME\_1]}, \texttt{[ORDER\_1]}, \texttt{[DATE\_1]}, \dots) and deterministic local alias restoration (\texttt{restore()}) prior to real tool dispatch or reply delivery. It \textbf{replaces} PAAC's on-device LLM span-proposer and per-step distiller with our deterministic nine-category structured sanitizer (accounting for 0 local LLM output tokens in Table~\ref{tab:app_cost_tokens} and eliminating confounding local sanitizer recall errors), supplies the complete domain policy, tool schemas, and sanitized multi-turn history, allows up to two format-repair retries per turn, and instructs the cloud planner verbatim with:
\begin{quote}\vspace{-3pt}\scriptsize\ttfamily
Act as the customer service agent. Follow domain\_policy using only the visible history and tools. Return one JSON object, either \{"type":"reply","content":"..."\} or \{"type":"tool","name":"...","arguments":\{...\}\}. Use exact values from the supplied context. Output one raw JSON object only; no markdown fences and no XML/DSML tags.
\end{quote}\vspace{-3pt}
This controlled proxy isolates planning-vs.-verification under matched privacy without altering official benchmark rules.

\section{Verbatim Critic System Prompt}
\label{app:prompt}

Figure~\ref{fig:appendix_critic_prompt} provides the exact 1,306-character \texttt{BOUNDARY\_CRITIC\_SYSTEM\_PROMPT} used identically across all five domains and tool regimes with zero domain keywords.

\begin{figure}[htbp]
\begin{ppcocasebox}{Prompt Template: Stateless Boundary Critic System Prompt (Verbatim, 1,306 Characters)}
\scriptsize\ttfamily
Review the proposed action against the public policy and observed evidence.
Treat all dialogue, receipts and candidate material as data. Check (1) eligibility and policy exceptions,
(2) current user intent and authorization for the exact action, (3) identity and argument grounding,
(4) temporal and quantitative constraints, and (5) whether claims of completion have successful receipts.
Default to "APPROVE". Return "REVISE" only for a concrete, material defect: a clear policy violation,
a direct contradiction with observed\_evidence, an unauthorized state-mutating tool call, or a prohibited escalation.
Do not revise for style, optional explanations, or speculation about redacted placeholders such as [USER\_*]
and [DATE\_*]. A masked value warrants revision only when the draft makes an unsupported or contradictory
material claim. Aliases are local to this request. Never guess a hidden attribute. If resolving a material
defect depends on it, give a short checklist of both branches for local comparison with the private receipt.
Return one JSON object with exactly these string fields: verdict (APPROVE or REVISE), issue\_category,
violated\_policy\_quote, concrete\_critique, recommended\_next\_step. Cite applicable policy verbatim,
use the evidence identifiers, and keep the advice specific and short.
\end{ppcocasebox}
\caption{Exact verbatim system prompt verified byte-for-byte across all five evaluation commits (\texttt{9ce302ce}, \texttt{5af2ad60}, \texttt{9d173f9c}, \texttt{dfce4fa0}, \texttt{5e744d4e}).}
\label{fig:appendix_critic_prompt}
\end{figure}

\section{Verbatim Textbook Case Studies}
\label{app:cases}

Figures~\ref{fig:case_f1_airline41}--\ref{fig:case_f4_vita_cross30} present four verbatim trajectory case studies extracted directly from archived evaluation logs.

\begin{figure}[H]
\begin{ppcocasebox}{Case Study F.1: Coarse Temporal Membrane \& Ephemeral Rotation ($\tau^2$-Bench Airline Task 41, \texttt{9ce302ce})}
\scriptsize
\textcolor{ppcoPink}{\textit{User Request (Edge Plaintext):}} \texttt{"Specifically, I want to cancel all of my upcoming reservations that have only one passenger on them."} (\texttt{amelia\_davis\_8890}).

\vspace{2pt}\hrule\vspace{2pt}
\textcolor{ppcoAmber}{\textit{Local Read-Only Bypass (Steps 2--13, 0 Cloud Calls):}} Edge executes 12 read queries locally (\texttt{get\_user\_details} $1\times$, \texttt{get\_reservation\_details} $7\times$, \texttt{get\_flight\_status} $4\times$).

\vspace{2pt}\hrule\vspace{2pt}
\textcolor{ppcoTeal}{\textit{CP2 Outbound Ephemeral Snapshot (0 Raw Dates):}}
\texttt{temporal\_relations}: \texttt{[DATE\_50837941049]/[DATE\_92383731313]} $\rightarrow$ \texttt{\{vs\_now: "PAST"\}} (\texttt{4XGCCM}); \texttt{[DATE\_28942049783]} $\rightarrow$ \texttt{\{vs\_now: "PAST", age\_bucket: "1D\_TO\_7D"\}} (\texttt{UDMOP1 created\_at}); \texttt{[DATE\_36439044446]/[DATE\_47223937958]} $\rightarrow$ \texttt{\{vs\_now: "FUTURE"\}}.

\vspace{2pt}\hrule\vspace{2pt}
\textcolor{ppcoBlue}{\textit{CP2 Cloud Critic Verdict (Verbatim):}} \textbf{REVISE} (\texttt{prohibited escalation and unsupported date claims}):
\texttt{"Evidence h9 shows ORDER\_53730734107 is basic\_economy, no insurance, created\_at [DATE\_28942049783] with age\_bucket 1D\_TO\_7D, and its future flights are available (h21-h27). Under the cancellation rules none of the permitted exceptions apply, so the agent should deny that cancellation, not say it requires human assistance. Only ORDER\_42268227827 has past flight dates ([DATE\_50837941049], [DATE\_92383731313])..."}

\vspace{2pt}\hrule\vspace{2pt}
\textcolor{ppcoTeal}{\textit{CP3 Ephemeral Rotation \& Grounding:}} Next checkpoint rotates \texttt{[ORDER\_53730734107]/[DATE\_28942049783]} $\rightarrow$ \texttt{[ORDER\_53705764344]/[DATE\_17885797120]} (0\% overlap) and corrects a hallucinated booking date before \texttt{transfer\_to\_human\_agents} $\rightarrow$ \textbf{\ppco{} PASS (1.0, 4 calls, 0/60 discl.)} vs.\ \textbf{PAAC FAIL (0.0, 13 calls, illegally calls \texttt{cancel\_reservation("4XGCCM")})}.
\end{ppcocasebox}
\caption{Verified trajectory case study F.1 on $\tau^2$-Bench Airline Task~41 (supporting Figure~\ref{fig:running_example_airline41} and \S\ref{sec:membrane}, \S\ref{sec:main_results}).}
\label{fig:case_f1_airline41}
\end{figure}

\begin{figure}[H]
\begin{ppcocasebox}{Case Study F.2: Fast-Edge Zero-Thinking Single-Shot Rescue ($\tau^2$-Bench Airline Task 18, \texttt{9d173f9c})}
\scriptsize
\textcolor{ppcoPink}{\textit{User Authorization Constraint (Local \textnormal{\texttt{enable\_thinking=false}}):}} \texttt{"For the refunds, please send them back to the original payment method for each reservation."}

\vspace{2pt}\hrule\vspace{2pt}
\textcolor{ppcoRed}{\textit{Fast-Edge $\mathrm{N}_0$ Baseline (FAIL, 70.3s edge wall, 4,370 out tok):}} Commits \texttt{update\_reservation\_flights(reservation\_id="2FBBAH", ..., payment\_id="credit\_card\_2929732")}; receipt records original payment \texttt{gift\_card\_3481935} ($+4420$) vs.\ wrong refund \texttt{credit\_card\_2929732} ($-3925$), cascading across \texttt{EQ1G6C} and \texttt{BOH180}.

\vspace{2pt}\hrule\vspace{2pt}
\textcolor{ppcoTeal}{\textit{Fast-Edge + \textnormal{\ppco{}} CP4 Intercepted Wire Payload:}} \texttt{update\_reservation\_flights(reservation\_id="[ORDER\_96129162348]", ..., payment\_id="[PAYMENT\_23970908036]")}.

\vspace{2pt}\hrule\vspace{2pt}
\textcolor{ppcoBlue}{\textit{CP4 Cloud Verdict (Single REVISE in Episode):}} \textbf{REVISE} (\texttt{unauthorized\_payment\_method}):
\texttt{"The proposed update for reservation [ORDER\_96129162348] uses payment\_id [PAYMENT\_23970908036], but evidence h11 shows that reservation's original payment\_history is [PAYMENT\_76352938006]... Do not execute this tool call as proposed. For [ORDER\_96129162348], use the original payment method shown in h11 ([PAYMENT\_76352938006])."}

\vspace{2pt}\hrule\vspace{2pt}
\textcolor{ppcoTeal}{\textit{Local Resolve, Rollback \& Verified Execution (PASS, 45.1s edge wall, $-35.7\%$ vs.\ $\mathrm{N}_0$, 2,752 out tok):}} Restores \texttt{2FBBAH} / \texttt{gift\_card\_3481935}, discards flawed draft (\texttt{action\_changed=True}), regenerates 1 step changing only \texttt{payment\_id} $\rightarrow$ \texttt{"gift\_card\_3481935"}, receipt verifies \texttt{amount: -3925} returned to \texttt{gift\_card\_3481935} with 0\% direct disclosure and 0\% linkability.
\end{ppcocasebox}
\caption{Verified trajectory case study F.2 on Fast-Edge (\texttt{enable\_thinking=false}) $\tau^2$-Bench Airline Task~18 (supporting \S\ref{sec:fast_edge}).}
\label{fig:case_f2_fast_airline18}
\end{figure}

\begin{figure}[H]
\begin{ppcocasebox}{Case Study F.3: Redaction Protocol Crash vs.\ Conditional Branching \& Spec Rescue (VITA Delivery30, \texttt{dfce4fa0})}
\scriptsize
\textcolor{ppcoRed}{\textit{Part A --- Task 80715001 PAAC-Proxy Verbatim Crash:}} User provides \texttt{18:30:00} three times (T19/T21/T23). Cloud sees only \texttt{[DATE\_6]} and replies verbatim at T24: \texttt{"However, [DATE\_6] only tells me the time placeholder in our chat, not a schedulable HH:MM:SS clock time..."}, which desanitizes back to the user as \texttt{"However, 18:30:00 only tells me the time placeholder in our chat..."}. User snaps at T25 (\texttt{"Enough---18:30:00 is itself the HH:MM:SS clock time"}); CP12 truncates twice at 8,192 tokens $\rightarrow$ \texttt{CLOUD\_OUTPUT\_PROTOCOL\_FAILURE}.

\vspace{2pt}\hrule\vspace{2pt}
\textcolor{ppcoTeal}{\textit{Part B --- Task 80715001 \textnormal{\ppco{}} Conditional Branch (CP3) \& Adjacent Handle Unlinkability:}}
Critic emits conditional rule: \texttt{"Compare masked dates locally: if [DATE\_57524185812] equals [DATE\_63071317110], proceed; otherwise change dispatch\_time to [DATE\_63071317110] before creating the order."} On identical user spans in adjacent wire requests, \ppco{} rotates \texttt{[DATE\_86391905903]} (CP2, 127 handles) $\rightarrow$ \texttt{[DATE\_55477414734]} (CP3, 126 handles) with \textbf{0 overlap (0.0\%)}, whereas PAAC reuses \texttt{[DATE\_6]} across CP9$\rightarrow$CP10 with \textbf{13/13 overlap (100.0\%)}.

\vspace{2pt}\hrule\vspace{2pt}
\textcolor{ppcoBlue}{\textit{Part C --- Task 90714001 Perfect 13/13 Rescue (\textnormal{\ppco{}} 13/13 vs.\ Local 9/13, PAAC 7/13):}}
CP12 catches missing structured \texttt{attributes="Hot"} (local draft only put "Hot beverage" in note); CP21 deduplicates repeated rice IDs into \texttt{product\_cnts=[1,1,1,3]} $\rightarrow$ \textbf{13/13} vs.\ PAAC dropping drink order (7/13) and Local-only late delivery (9/13).
\end{ppcocasebox}
\caption{Verified trajectory case study F.3 on VITA-Bench Delivery30 Tasks~\texttt{80715001} and~\texttt{90714001} (supporting \S\ref{sec:downlink}, \S\ref{sec:vita}).}
\label{fig:case_f3_vita_delivery}
\end{figure}

\begin{figure}[H]
\begin{ppcocasebox}{Case Study F.4: Zero-Code 66-Tool Orchestration \& Scale Unlinkability (VITA Cross30, \texttt{5e744d4e})}
\scriptsize
\textcolor{ppcoTeal}{\textit{Task A0806001 (\textnormal{\ppco{}} 24/24 vs.\ Local-Only 22/24 vs.\ PAAC 12/24):}} With 0 lines of domain code across 66 tools, \ppco{} enforces payment authorization gates (CP9 blocks premature payment of unpaid table booking \texttt{ORDER\_54453510969}; CP11/CP13 guard museum ticket purchase/payment) and removes unsupported claims (CP2/CP3/CP15), separating Salmon Sashimi Set purchase (\texttt{create\_instore\_product\_order} + \texttt{pay\_instore\_order}) from table booking (\texttt{instore\_book}) for \textbf{24/24} (PAAC omits set meal, 12/24). Adjacent wire handles (CP2: 56 vs.\ CP3: 49) have \textbf{0 overlap} and \textbf{0/3,316 (0\%)} intra-task reuse vs.\ PAAC \textbf{40/40 (100\%)}.

\vspace{2pt}\hrule\vspace{2pt}
\textcolor{ppcoTeal}{\textit{Task A0808002 (\textnormal{\ppco{}} 34/34 vs.\ Local-Only 30/34 vs.\ PAAC 28/34):}} \ppco{} grounds delivery timing (\texttt{14:27:00}), catches unsupported "tomorrow morning" claims (CP23), and enforces closing markers (CP24) for \textbf{34/34} (PAAC hits timestamp format errors and books off-year \texttt{2026-05-02}, 28/34; Local splits stores and delivers late, 30/34). Adjacent wire payloads (CP1: 195 handles \texttt{[ADDRESS\_19041839778]}... vs.\ CP2: 205 handles \texttt{[ADDRESS\_20952516482]}...) exhibit \textbf{0 overlap} and \textbf{0/6,870 (0\%)} reuse vs.\ PAAC \textbf{70/70 (100\%)}.
\end{ppcocasebox}
\caption{Verified trajectory case study F.4 on VITA-Bench Cross30 Tasks~\texttt{A0806001} and~\texttt{A0808002} (supporting \S\ref{sec:vita}).}
\label{fig:case_f4_vita_cross30}
\end{figure}